\documentclass[fleqn,usenatbib]{mnras}

\usepackage{newtxtext,newtxmath}

\usepackage[T1]{fontenc}

\DeclareRobustCommand{\VAN}[3]{#2}
\let\VANthebibliography\thebibliography
\def\thebibliography{\DeclareRobustCommand{\VAN}[3]{##3}\VANthebibliography}

\usepackage{graphicx}	
\usepackage{amsmath}	
\usepackage{subcaption}
\usepackage{float}
\usepackage{mathtools}

\newcommand{\gadget}{\textsc{GADGET-4}}

\newcommand{\dd}[1]{\ensuremath{\mathrm{d}#1}}                          
\newcommand{\dv}[2]{\ensuremath{\frac{\dd{#1}}{\dd{#2}}}}               
\newcommand{\vb}[1]{\ensuremath{\textit{\textbf{#1}}}}                    

\newcommand{\Msun}{\ensuremath{\mathrm{M}_{\sun}}}              
\newcommand{\Mtwo}{\ensuremath{M_{200}}}               
\newcommand{\ctwo}{\ensuremath{c_{200}}}                        
\newcommand{\rtwo}{\ensuremath{r_{200}}}                        
\newcommand{\Vtwo}{\ensuremath{V_{200}}}                        
\newcommand{\Vmax}{\ensuremath{V_\mathrm{max}}}                        
\newcommand{\rs}{\ensuremath{r_\mathrm{s}}}                     
\newcommand{\kmps}{\ensuremath{\mathrm{km}\,\mathrm{s}^{-1}} }  
\newcommand{\Gyr}{\ensuremath{\mathrm{Gyr}}}                    
\newcommand{\Myr}{\ensuremath{\mathrm{Myr}}}                    
\newcommand{\kpc}{\ensuremath{\mathrm{kpc}}}                    
\newcommand{\Mpc}{\ensuremath{\mathrm{Mpc}}}                    
\newcommand{\cMpc}{\ensuremath{\mathrm{cMpc}}}                  

\title[The future of the Local Group]{The future of the Local Group in a cosmological context}

\author[H\"akkinen et al.]{Jenni H\"akkinen$^{1,2}$\thanks{Corresponding author: jenni.hakkinen@helsinki.fi},
Till Sawala$^{1}$,
G\'abor R\'acz$^{1}$,
Maria Kolesnikova$^{1}$,
Peter H. Johansson$^{1}$, and
\newauthor
Alexander Rawlings$^{3,4,1}$
\\
$^{1}$Department of Physics, University of Helsinki, Gustaf H\"allstr\"omin katu 2, FI-00014 Helsinki, Finland\\
$^{2}$Institute for Computational Cosmology, Department of Physics, Durham University, South Road, Durham DH1 3LE, United Kingdom\\
$^{3}$Max-Planck-Institut f\"ur Astrophysik, Karl-Schwarzschild-Str. 1, 85741 Garching, Germany\\
$^{4}$Excellence Cluster ORIGINS, Boltzmannstra\ss{}e 2, 85748 Garching, Germany\\
}

\date{Accepted XXX. Received YYY; in original form ZZZ}

\pubyear{2026}

\begin{document}
\label{firstpage}
\pagerange{\pageref{firstpage}--\pageref{lastpage}}
\maketitle

\begin{abstract}
Predicting the future evolution of the Local Group, and the possible merger of the Milky Way and the Andromeda Galaxy, requires calculations based on the present-day state of the galaxy group. Several recent studies have examined the effects of the known uncertainties in the observables, including the masses, positions, and velocities of the Local Group's most massive galaxies. However, models designed to sample observational uncertainties still make several simplifying assumptions, ignoring the effects of large-scale tidal fields and dark matter substructure in the system. To investigate these effects, we follow the evolution of about 1\,000 Local Group analogues in a large cosmological $N$-body simulation for 10\,Gyr into the future. We compare the results of the fully cosmological simulation to both idealised $N$-body simulations and semi-analytical orbital models, which make additional assumptions about dynamical friction and the galaxies' mass evolution. We find that while orbital models approximately reproduce the population-averaged merger fraction, they are highly sensitive to the halo concentrations, specifically to that of the lower-mass halo. On average, the cosmological simulation predicts more mergers than the idealised simulations and semi-analytical models. For all methods, the transverse velocity remains the dominant source of uncertainty, highlighting the importance of accurate proper motion measurements for Andromeda. However, while future observations may reduce the uncertainties in the observables, more complex simulations will be required to accurately predict the evolution and fate of the Local Group.
\end{abstract}




\section{Introduction} \label{sec:intro}
The future evolution of the Local Group (LG) largely depends on whether its two dominant galaxies, the Milky Way (MW) and the Andromeda Galaxy (M31), will merge. Their present negative radial velocity makes an eventual encounter plausible, but the relative transverse velocity, the distribution of mass within and around the main galaxies, and the transfer of orbital energy and angular momentum all affect whether they coalesce, undergo one or more distant passages, or avoid a merger for at least the next 10 billion years \citep[see also the review by][]{strigari_timing_2025}.

Numerical studies of a possible MW--M31 merger extend back at least to \citet{dubinski_using_1996}, who explored encounters between models of the two galaxies with different dark matter haloes. Using simulations that included gas and a diffuse intragroup component, \citet{cox_collision_2008} subsequently investigated the encounter, the redistribution of stars, and the structure of the merger remnant. These studies illustrated how an interaction could transform the two spiral galaxies into a single elliptical, although the poorly constrained transverse motion of M31 limited the predictive power of the adopted orbits.

The first direct proper-motion measurements of M31 with the \textit{Hubble Space Telescope} (HST) \citep{sohn_m31_2012} supported a nearly radial approach towards the MW \citep{van_der_marel_m31_2012a} with a transverse velocity of approximately 17\,\kmps for the MW--M31 orbit. Including the third-most massive LG galaxy, the Triangulum Galaxy (M33), \citet{van_der_marel_m31_2012b} combined these measurements with collisionless $N$-body simulations and semi-analytical integrations of the MW--M31--M33 system. Their study already sampled uncertainties in the initial phase-space coordinates and masses of the galaxies, and predicted a first MW--M31 pericentre after approximately $3.9\,\Gyr$ and a merger after approximately $5.9\,\Gyr$. This established the now widely adopted picture of an inevitable MW--M31 merger.

Subsequent measurements with the \textit{Gaia} satellite allowed a less radial orbit \citep{van_der_marel_first_2019,salomon_proper_2021} with a MW--M31 transverse velocity of approximately $82\,\kmps$, which could decrease the likelihood of the expected merger. \citet{sawala_no_2025} revisited the question of whether a MW--M31 merger would occur within the next $10\,\Gyr$. Sampling the observational uncertainties in the properties of the MW, M31, M33, and the Large Magellanic Cloud (LMC) and propagating them through semi-analytical orbital integrations resulted in a merger probability of approximately $50\%$ within the next $10\,\Gyr$. While the inclusion of M33 increased this probability, including the LMC reduced it, demonstrating the potential importance of the LG's most massive satellite galaxies. This result has prompted renewed discussion of the future of the LG \citep{font_star-crossed_2025}, with implications also extending to the evolution of its satellite systems \citep{pilipenko_stability_2025}.

Several recent works have examined the dependence of the merger probability on the assumed observables and the integration method. \citet{wu_fate_2026} adopted revised M31 and M33 proper motions based on \citet{wu_revisiting_2025}, favouring a more radial MW--M31 orbit with a transverse velocity of approximately $47\,\kmps$, together with a higher M31 halo concentration. Using the public orbital integration framework of \citet{sawala_no_2025} and the same semi-analytical prescriptions, they obtained a fiducial merger probability of $90\%$ within $10\,\Gyr$ and, among merging systems, a median merger time of $6.5^{+1.3}_{-1.5}\,\Gyr$. They also showed that the average effect of M33 and the LMC on the outcome depends on the remaining assumptions, such as the inclusion of the reflex motion of the M31 and MW discs, respectively. \citet{Guo-2026} also performed idealised $N$-body simulations with updated proper motions, finding first MW--M31 pericentres after $4.0$, $4.4$, and $4.8\,\Gyr$ for the pair alone, with the LMC, and with both the LMC and M33, respectively. \citet{zhou_influence_2026} included cosmic expansion in idealised $N$-body simulations, finding little effect for low-tangential-velocity encounters but appreciable delays for orbits with larger pericentres.

Several other studies have also tested backward orbital reconstructions against histories measured in cosmological simulations. \citet{Hartl-2025} found that only approximately $10\%$ of 597 LG analogues in IllustrisTNG300 satisfied their isolated two-body matching criterion. \citet{Verma-2026} found small average discrepancies in backward integrations of outer LG dwarf galaxies in IllustrisTNG100 over the preceding 6\,Gyr, but increasing scatter at earlier times. Using controlled resimulations informed by IllustrisTNG analogues, \citet{Zeng-2026} examined a past MW--M31 encounter in cold and self-interacting dark matter models, finding that compact stellar components could survive passages that disrupted diffuse stellar haloes. These studies, however, concern past evolution rather than projections to the future.

Very recently published M31 proper motions from \textit{Gaia} Data Release 4 (DR4) \citep{jimenez-arranz_gaia_2026} would imply a much higher transverse velocity of approximately $180\,\kmps$ \citep{sawala_implications_2026}. If confirmed, such a high velocity would not only make a MW--M31 merger extremely unlikely but also have major implications for the mass and past evolution of the LG. It is worth noting that these measurements appear inconsistent with both the earlier \textit{Gaia} and HST results discussed before, and they are highly unlikely under a standard cosmological $\Lambda$CDM prior \citep{Sawala-2023}. They are also contradicted by even more recent proper motions derived from the same DR4 data by \citet{wu_proper_2026}, who find a transverse velocity of only about $20\,\kmps$, which would entail a much higher merger probability. For the time being, we consider the true value of the transverse velocity to remain unresolved. Rather than attempting to make a single, precise prediction of the LG's future evolution, we focus here on additional uncertainties beyond mere observational precision.

The calculations of \citet{sawala_no_2025} and \citet{wu_proper_2026,wu_fate_2026} propagate observational uncertainties through simplified models with fixed masses and concentrations, using idealised dynamical friction and merger prescriptions. They omit unresolved satellites and substructure, halo angular momenta, diffuse surrounding matter, the effects of the local environment, and cosmological acceleration. Comparisons with selected $N$-body simulations can only test the orbital integration under controlled conditions.

To assess the impact of the previously neglected effects, we evolve a large sample of LG analogues from a cosmological simulation into the future. The simulation set-up and identification of the analogues at $z=0$ are described in Sec.~\ref{sec:simulation_analogues}. Comparison with simplified orbital integrations allows us to assess the cumulative effects omitted from those models, including effects associated with matter that is poorly constrained observationally. Additional comparisons with idealised $N$-body simulations allow us to distinguish the combined effects of cosmology, tides, and substructure from further simplifications implicit in the simple orbital model. In Sec.~\ref{sec:following_analogues} we describe how the LG analogues are evolved into the future using the three different methods. We present our findings in Sec.~\ref{sec:results}, followed by the discussion and conclusions.

\section{Local Group analogues}\label{sec:simulation_analogues}
To study how the LG evolves in a cosmological setting, we define a sample of LG analogues at $z=0$ from a large cosmological $N$-body simulation. The selected analogues form the initial conditions for the subsequent analysis of the LG's future using the cosmological simulation, idealised simulations, and orbital integration.

\subsection{Cosmological simulation}
We have performed a cosmological dark matter-only simulation in a periodic box of side length $L = 400\,\cMpc$ from redshift $z=63$ to $15\,\Gyr$ into the future. The simulation was run using the \gadget{} code \citep{springel_simulating_2021}, with a particle mass resolution of $m_\mathrm{dm}=8.4\times10^8\,\Msun$ (in total $1440^3$ particles) and a gravitational softening length of $\epsilon_\mathrm{cosmo}=5.6\,\mathrm{c}\kpc$. With a fixed comoving softening, the physical softening is initially very small and then grows with the scale factor $a$. To prevent the physical softening length from growing further after $a=1$, the maximum physical softening length is fixed to the comoving softening length at $a=1$, i.e. $\epsilon_\mathrm{phys,\,max}=5.6\,\kpc$. The particles are softened using a cubic spline kernel \citep{1985A&A...149..135M}, which is the standard for the code.

\subsubsection{Initial conditions}
The initial conditions were created with the \textsc{MUSIC2--monofonIC} code \citep{michaux_accurate_2020} using second-order Lagrangian perturbation theory \citep{jenkins_second-order_2010}, a simple cubic initial particle load, and a $z=0$ transfer function from CAMB \citep{lewis_camb_1999}. We adopt the Dark Energy Survey Year 3 \citep[D3A]{abbott_dark_2022} '$3\times2$ pt + All Ext.' $\Lambda$CDM cosmology, similar to the \textsc{flamingo} \citep{schaye_flamingo_2023} and \textsc{colibre} \citep{schaye_colibre_2026} simulations. In this cosmology, the dimensionless Hubble constant is $h=0.681$, the density parameters for total matter, dark energy, and baryonic matter are $\Omega_\mathrm{m}=0.306$, $\Omega_\Lambda=0.694$, and $\Omega_\mathrm{b}=0.0486$, respectively. The power-law index of the primordial matter power spectrum is $n_\mathrm{s}=0.967$, and the linear root-mean-square matter density contrast at $z=0$ in spheres of radius $8 h^{-1} \,\Mpc$ is $\sigma_8=0.807$.

\subsubsection{Subhalo catalogues}
We identify dark matter haloes in the simulation using the friends-of-friends (FOF) group finder 
\citep{davis_fof_1985} with a linking length of $b=0.2$ times the mean interparticle separation. Within those FOF groups, we identify self-bound dark matter subhaloes using \textsc{subfind-hbt}, a variant of the \textsc{subfind} algorithm \citep{springel_subfind_2001} that uses the hierarchical bound tracing (HBT) algorithm \citep{han_resolving_2012} to identify subhalo candidates in the group catalogue based on subhalo membership at the previous time step. We construct a merger tree to link subhaloes to their descendants across outputs. We save an output every $100\,\Myr$ from $z=39.9$ up to $z=-0.61$, corresponding to 15\,Gyr in the future.

At $z=0$, the \textsc{subfind-hbt} algorithm identifies $\sim 3.9 \times 10^6$ dark matter subhaloes, which will be used for the initial selection of LG analogues described in Section~\ref{sec:identifying_analogues}. The minimum mass of a resolved subhalo is $1.7\times10^{10}\,\Msun$. We use the subhalo masses, positions, and velocities provided by the \textsc{subfind} catalogue.

The subhalo mass (\texttt{SubhaloMass}) is the sum of the masses of all particles that are gravitationally bound to the subhalo, excluding those bound to possible satellite subhaloes. Because bound particles can lie outside $\rtwo$, which is the radius of a sphere whose enclosed average density is 200$\times$ the critical density of the Universe, the \textsc{subfind} masses are, on average, slightly larger than the $\Mtwo$ masses enclosed by this sphere. Throughout this work (excluding the concentration parameter calculation in Sec.~\ref{sec:concentrations}), we use the subhalo masses as a proxy for $\Mtwo$, and in our final analogue sample, the median difference between the two is about 2.8\%. We use the subhalo masses instead of the $M_{200}$ masses of the FOF haloes, as for systems with masses and separations similar to our LG analogues, spheres of radius $\rtwo$ around the two subhaloes may overlap.

The subhalo position (\texttt{SubhaloPos}) is given as the position of the particle with the minimum potential energy within the subhalo. The subhalo velocity (\texttt{SubhaloVel}) is the mass-weighted mean peculiar velocity of all particles bound to the subhalo. As \gadget{} records only the peculiar velocities of the subhaloes with respect to the comoving frame, we include the Hubble flow in the total velocities used in further analysis to enable comparison with physical velocity estimates.

\subsection{Selecting candidate analogues from the simulation}\label{sec:identifying_analogues}
We identify candidate LG analogues from the cosmological simulation at $z=0$. For this, we use broad selection criteria that cover observational estimates, aiming to find many systems that are similar to the LG but not its exact clones. We also set observational reference points for each of the $z=0$ properties, to which we can compare our candidate analogues later.

We begin by identifying subhaloes at $z=0$ in the mass range $[0.5, 3]\times10^{12}\,\Msun$, which is in agreement with various estimates of the MW and M31 masses, discussed thoroughly in \citet{sawala_no_2025}. Following their work, we adopt $M_\mathrm{MW}^\mathrm{obs} = (1.0 \pm 0.2) \times 10^{12}\,\Msun$ and $M_\mathrm{M31}^\mathrm{obs} = (1.3 \pm 0.4) \times 10^{12}\,\Msun$ as the reference points for the two subhalo masses. We find $\sim 2.0 \times 10^5$ candidate subhaloes in this mass range.

We continue by selecting pairs of subhaloes whose separation is within the range $[0.5, 1]\,\Mpc$. The MW--M31 separation is well constrained to $r^\mathrm{obs} = 761 \pm 11\,\kpc$ \citep{li_sub-2_2021,chamberlain_implications_2023}, which will be our reference point. In practice, we use the KD-tree algorithm \citep{maneewongvatana_analysis_1999} implemented in SciPy \citep{virtanen_scipy_2020} to find the nearest neighbours of our candidate subhaloes and select pairs that fall within the desired separation range. At this point, the MW is assigned as the less massive and M31 the more massive subhalo of the pair. We also set a lower limit of $1.5\times10^{12}\,\Msun$ for the total mass of the two subhaloes, in line with the observational estimate of $M_{\mathrm{MW}+\mathrm{M31}}^\mathrm{obs} = (2.5\pm 0.8) \times 10^{12}\,\Msun$ in \citet{strigari_timing_2025}. After the mass and distance selection, $9\,599$ LG candidates remain.

To restrict our sample to true LG-like pairs, we further exclude analogues that contain a third subhalo with a mass above $5\times10^{11}\,\Msun$ within $2\,\Mpc$ from their centre, defined as the arithmetic mean of the MW and M31 subhalo positions. After this isolation criterion, $3\,088$ candidates remain.

We continue by selecting pairs whose relative radial and transverse velocities are within $[-150, -50]\,\kmps$ and $[0, 150]\,\kmps$, respectively. Observationally, the radial velocity is relatively well constrained, and we use $v_\mathrm{r}^\mathrm{obs}=-109.3 \pm 4.4\,\kmps$ \citep{van_der_marel_m31_2012a} as our reference value. The transverse velocity, however, is considerably more uncertain due to the difficulty in measuring the proper motion of M31. For this work, we adopt the estimate of $v_\mathrm{t}^\mathrm{obs} = 46.6 \pm 24.0\,\kmps$ by \citet{wu_revisiting_2025}. Adopting the velocity thresholds leads to an initial sample of $1\,072$ LG candidates. We note that the higher of the two DR4-based transverse velocities discussed in Section~\ref{sec:intro} lies outside this selection range.

\subsubsection{Satellite subhaloes}
\begin{figure}
    \centering
    \includegraphics[width=\linewidth]{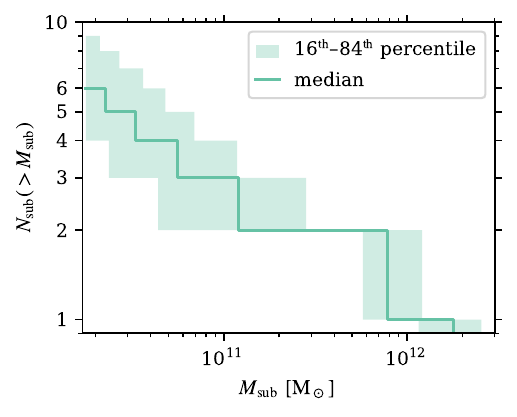}
    \caption{Cumulative mass function of the member subhaloes in the LG analogues, showing the number of subhaloes $N_\mathrm{sub}$ above a certain subhalo mass $M_\mathrm{sub}$. The solid line shows the median, and the shaded region shows the $16^\mathrm{th}\mbox{--}84^\mathrm{th}$ percentile range across the initial analogue sample. The gap between the second and the third most massive subhalo separates the two main subhaloes from potential satellites.}
    \label{fig:cmf}
\end{figure}

For these candidates, we identify ``satellites'' as additional subhaloes within $1\,\Mpc$ from the pairs' midpoint.\footnote{This definition is based on distance alone and does not require a satellite to be bound to either main halo.} The minimum mass is set by the resolution of the simulation, $1.7\times10^{10}\,\Msun$, which corresponds to 20 dark matter particles. We find one or more satellites for $1\,043$ analogues, with a median of four satellites per analogue. The median satellite mass and its standard deviation are $M_\mathrm{sat} = (4.2\pm8.0)\times10^{10}\,\Msun$. The maximum and minimum mass of a satellite are $5.0\times10^{11}\,\Msun$ and $1.7\times10^{10}\,\Msun$, respectively. Fig.~\ref{fig:cmf} shows the median and $16^\mathrm{th}\mbox{--}84^\mathrm{th}$ percentile range of the number of subhaloes $N_\mathrm{sub}$ above a certain subhalo mass $M_\mathrm{sub}$ in the LG analogue sample. We see that the third most massive subhalo has a typical mass of about $1.5\times10^{11}\,\Msun$. While the maximum satellite mass is possibly close to the MW analogue mass for a few analogues, it is still consistent with existing upper mass limits for M33 \citep{kam_h_2017}. The real LG is expected to have approximately three dwarf galaxies in this mass range \citep{strigari_timing_2025}.

\subsection{Subhalo concentrations}\label{sec:concentrations}
Mass--concentration relations based on cosmological simulations predict the concentration parameter $c\sim8\mbox{--}10$ for dark matter subhaloes of mass $\sim10^{12}\,\Msun$ \citep{wang_universal_2020,ludlow_mass-concentration-redshift_2016,prada_halo_2012,klypin_dark_2011}, weakly depending on the chosen definition of the concentration parameter \citep{strigari_timing_2025}. As we have the needed particle information from our cosmological simulation, we calculate the actual concentration parameters of our analogue subhaloes.

We define the concentration parameter $\ctwo \equiv \rtwo / \rs$, where $\rs$ is the scale radius of the subhalo. The mass of the subhalo within a sphere of radius $\rtwo$ is given by
\begin{equation}
    \Mtwo = \frac{4}{3}\pi \rtwo^3 200 \rho_\mathrm{crit},
\end{equation}
where $\rho_\mathrm{crit}$ is the critical density of the Universe,
\begin{equation}
    \rho_\mathrm{crit} = \frac{3 H_0^2}{8\pi G}.
\end{equation}
Here $H_0$ is the Hubble constant, and $G$ is the gravitational constant.
The corresponding circular velocity is then given by
\begin{equation}
    \Vtwo = \left(\frac{G\Mtwo}{\rtwo}\right)^{1/2}.
\end{equation}
Assuming the Navarro--Frenk--White (NFW) density profile \citep{NFW-1997}, we obtain the following relation between $\Vtwo$ and the maximum circular velocity $\Vmax$ \citep{klypin_resolving_2001,klypin_dark_2011,prada_halo_2012}
\begin{equation}\label{eq:VmaxV200}
    \frac{\Vmax}{\Vtwo} = \left(\frac{0.216 \ctwo}{f(\ctwo)}\right)^{1/2},
\end{equation}
where
\begin{equation}\label{eq:fc}
    f(c) = \ln{(1+c)} - \frac{c}{1+c}.
\end{equation}
For each subhalo, $\Vmax$ is given directly by the \textsc{subfind} catalogue, calculated only using the subhalo's bound particles as any substructure may bias the value too high. To be consistent with this, we calculate $\rtwo$, $\Mtwo$, and $\Vtwo$ using the same set of particles, centred on the most bound particle of the subhalo. This leads to a slight underestimation of these quantities, with the median absolute difference of the bound-particle and all-particle estimates for $\rtwo$ and $\Vtwo$ being roughly $1\%$ and for $\Mtwo$ roughly $3\%$. However, this definition of $M_{200}$ gives us very similar masses to the subhalo masses given by \textsc{subfind}.

While solving for $\ctwo$ using equations \eqref{eq:VmaxV200} and \eqref{eq:fc} can result in poor estimates for cluster-size haloes with large substructures and low concentrations, for haloes with $c>5$ the deviation from directly fitting the density profile should be less than a few per cent \citep{prada_halo_2012}. This way, we avoid issues related to binning the profiles of subhaloes with particle numbers varying from a few hundred to several thousand. Consequently, we calculate $\ctwo$ only for the two main subhaloes in our LG analogues, as the smaller satellite subhaloes do not generally have enough particles for a reliable estimate of $\rtwo$ due to the mass resolution limit in the simulation.

\begin{figure}
    \centering
    \includegraphics[width=\linewidth]{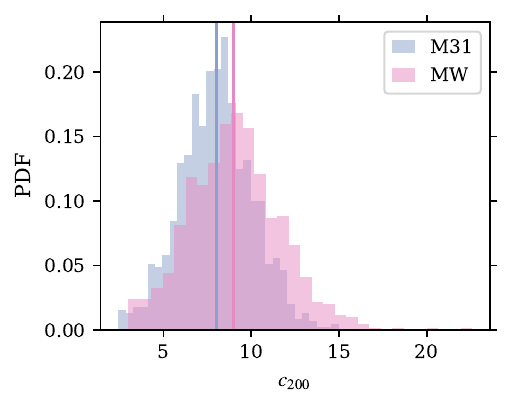}
    \caption{The probability density functions (PDFs) of the concentration parameter $\ctwo$ for the MW and M31 subhaloes in the initial analogue sample at $z=0$. The vertical lines show the median values of the distributions, with M31 in blue and the MW in pink. As the more massive halo, the average $\ctwo$ values for M31 are slightly lower than those for the MW.}
    \label{fig:c200}
\end{figure}

The distributions of $\ctwo$ values for the MW and M31 subhaloes are shown in Fig.~\ref{fig:c200}. Their medians and standard deviations are $\ctwo^\mathrm{MW}=9.0 \pm 2.6$ and $\ctwo^\mathrm{M31}=8.0 \pm 2.1$, respectively. These are lower than the concentrations assumed in previous semi-analytical studies \citep{sawala_no_2025,wu_fate_2026,zhou_influence_2026} while being consistent with published estimates \citep{strigari_timing_2025}, which allows us to test the sensitivity of the method to the adopted value.

\section{Future evolution of Local Group analogues}\label{sec:following_analogues}
We study the future evolution of our LG analogues using three different methods: the cosmological simulation, idealised $N$-body simulations, and a semi-analytical orbital model. Although in the cosmological simulation we can follow the mergers based on the subhalo numbers alone, to enable consistency with the idealised simulations and the orbital model, we set a fixed physical merger threshold of $25\,\kpc$, which corresponds to the median scale radius of our selected subhaloes. The value of our adopted merger threshold is approximately twice the sum of the scale radii of the MW and M31's stellar discs, which also limits the applicability of our dark matter only simulations. Galaxies that come closer than this are almost certain to coalesce, as demonstrated in \cite{Lahen-2018}. The subhaloes are considered to be merged when their separation first crosses this threshold. \citet{sawala_no_2025} studied the effect of the merger thresholds on the semi-analytical prediction and found no significant difference between thresholds of $20\,\kpc$ and $30\,\kpc$. 

\subsection{Cosmological evolution and the final analogue sample}\label{sec:filtering_analogues}
We follow the MW and M31 subhaloes in the LG analogues through the simulation outputs every $100\,\Myr$ from $z=0$ to 15\,Gyr into the future and analyse the evolution of their masses and separations. To compare the evolution of the analogues in the simulation to the predicted orbits from the semi-analytical integration, we use cubic spline interpolation on the subhalo positions at 1\,Myr intervals between $z=0$ and the 150 subsequent outputs.

After following the subhaloes in the simulation, we have identified two distinct categories of unphysical behaviour for our candidate LG analogues, meaning that their evolution in the simulation is likely affected by numerical effects:
\begin{enumerate}
    \item Even though we use a selection criterion that excludes MW--M31 pairs with a third massive subhalo within $2\,\Mpc$ at $z=0$, this does not fully prevent the presence of one as the simulation progresses. In seven cases, either the MW or the M31 subhalo merges with another subhalo of mass above $10^{14}\,\Msun$, which is not expected to happen for the real LG. In two of these, the other subhalo also disperses soon after the merger.
    \item In 48 cases (4.5\% of the total), either the MW or M31 subhalo disperses while still at large separation, often close to apocentre following a previous close encounter. In 40 cases (3.7\%), as the bound particle number drops below the subhalo threshold, the particles of the dispersing subhalo are assigned to the remaining subhalo, leading to an apparent merger from a large separation. In 8 cases (0.7\%), the dispersing subhalo is outside of the other subhalo, in which case it disappears from the merger tree.
\end{enumerate}
After excluding these 55 candidates, we are left with a final sample of 1017 LG analogues for the remaining analysis. The $z=0$ selection criteria for the initial sample, observational reference values, and properties of both the initial and final analogue samples are summarised in Table~\ref{tab:selection_criteria}.
\begin{table*}
	\centering
	\caption{Properties of the LG analogues at $z=0$. For each property, we show the selection criteria and the observational reference value as well as the median and standard deviation of both the initial and final analogue sample from the simulation. We note that $\ctwo$ is not used for restricting either sample.}
	\label{tab:selection_criteria}
	\begin{tabular}{lcccc}
		\hline
		Property & Selection criteria & Reference value & Initial sample (med. $\pm$ std.) & Final sample (med. $\pm$ std.) \\
		\hline
		$M_\mathrm{MW}\,[10^{12}\,\Msun]$ & $[0.5, 3]$ & $(1.0 \pm 0.2)$ & $0.8\pm0.3$ & $0.8\pm0.4$ \\
        $M_\mathrm{M31}\,[10^{12}\,\Msun]$ & $[0.5, 3]$ & $(1.3 \pm 0.4)$ & $1.8\pm0.6$ & $1.9\pm0.6$ \\
        $M_{\mathrm{M31} + \mathrm{MW}}\,[10^{12}\,\Msun]$ & $\geq1.5$ & $(2.5 \pm 0.8)$ & $2.7\pm0.8$ & $2.7\pm0.7$ \\
        $r\,[\kpc]$ & $[500, 1\,000]$ & $761\pm11$ & $686\pm132$ & $688\pm133$ \\
        $v_\mathrm{r}\,[\kmps]$ & $[-150, -50]$ & $-109.3\pm4.4$ & $-78.3\pm24.1$ & $-79.2\pm24.3$ \\
        $v_\mathrm{t}\,[\kmps]$ & $[0, 150]$ & $46.6\pm24.0$ & $59.2\pm35.6$ & $59.8\pm35.5$ \\
        $c_{200}^\mathrm{MW}$ & -- & $10.0\pm2.0$ & $9.0\pm2.6$ & $9.1\pm2.5$ \\
        $c_{200}^\mathrm{M31}$ & -- & $10.0\pm2.0$ & $8.0\pm2.1$ & $8.0\pm2.1$ \\
		\hline
	\end{tabular}
\end{table*}

\subsection{Idealised simulations}
To separate the effects of cosmological expansion \citep{zhou_influence_2026}, large-scale tidal fields, and dark matter substructure from additional simplifications about dynamical friction and mass evolution, we also set up an idealised $N$-body simulation for each LG analogue in our sample. The initial conditions for these comprise a set of NFW haloes truncated at $\rtwo$, constructed using \textsc{galpy} \citep{bovy_galpy_2015}. The initial positions, velocities, and masses of the haloes are those extracted from the subhalo catalogue for all resolved LG member subhaloes in the cosmological simulation at $z=0$. For the MW and M31 analogues, we also use concentrations measured from the simulation, while for their lower-mass satellites with too few particles for a reliable $\ctwo$ estimate, we use a default value of $\ctwo^\mathrm{sat}=10$. Each halo is assumed to have an isotropic velocity distribution.

The numerical integration was performed with the \textsc{GravHopper} code \citep{gravhopper}, using a Barnes--Hut tree summation. For our fiducial sample, we used fixed global time steps of $\Delta t=2\,\Myr$ and the same mass resolution as in the cosmological simulation. To enable a more direct comparison with the \gadget{} simulation, we implemented a spline softening kernel and used a softening length of $\epsilon_\mathrm{ideal}=5.6\,\kpc$, identical to that of the cosmological simulation after $z=0$. The positions of the haloes were determined at each time step using the shrinking-sphere method \citep{power_inner_2003}. In Appendix~\ref{appendix:resolution}, we show that the results of these simulations are not substantially affected by the particular numerical choices.

Compared to the cosmological simulation, the idealised simulations lack the effects of halo angular momenta, triaxiality, velocity anisotropy, and substructure beyond that resolved in distinct subhaloes in the cosmological simulation. They also ignore the effects of additional matter within the LG, the external environment, and cosmic expansion. However, in common with the cosmological simulation and in contrast to the semi-analytical integration, they model dynamical friction, mass transfer, and mergers ab initio.

\subsection{Semi-analytical model}
We adopt the semi-analytical model (SAM) used in \citet{sawala_no_2025}, where it is also described in detail. In this model, the orbits are integrated numerically using a leapfrog algorithm in the centre-of-mass frame with a fixed time step size of $\Delta t=1\,\Myr$.  We initialise subhalo masses, positions, velocities and concentrations as in the idealised simulations. We include the MW and M31, and up to four satellites. As the integrated haloes are extended objects, the gravitational force between them is softened using a Plummer softening kernel with a constant softening length of $\epsilon_\mathrm{SAM}=20\,\kpc$. \citet{sawala_no_2025} found that the merger probability remained very similar when the softening length was varied from 10 to 30\,kpc.

In general, when considering the interaction between two orbiting haloes, one of which is a host and the other a satellite, the effect of dynamical friction is estimated using a modified Chandrasekhar formula \citep{cautun_aftermath_2019}. This gives the acceleration of an extended satellite \citep{white_note_1976} due to dynamical friction \citep{binney_galactic_2008} as
\begin{equation}\label{eq:dyn_fric}
    \dv{\textit{\textbf{v}}}{t} = -\frac{4\pi G^2 M \rho \ln{\Lambda}}{v^2} \left[ \mathrm{erf}(X) - \frac{2X}{\sqrt{\pi}} \mathrm{e}^{-X^2} \right] \frac{\textit{\textbf{v}}}{v},
\end{equation}
where $\mathbf{v}$ is the velocity of the satellite relative to the host, $G$ is the gravitational constant, $\rho$ is the density of the host at the position of the satellite, $X = v/(\sqrt{2}\sigma)$ is the ratio between the orbital speed of the satellite $v$ and the one-dimensional velocity dispersion of the host $\sigma$ at the location of the satellite, and $\Lambda = r / \varepsilon$ is the Coulomb factor that depends on the host-satellite separation $r$ and a scale length \citep{jethwa_magellanic_2016}
\begin{equation}
    \varepsilon = 
    \begin{cases}
        2.2r_\mathrm{s} - 14\,\kpc & \mathrm{if}\ r_\mathrm{s} \geq 8\,\kpc, \\
        0.45r_\mathrm{s} & \mathrm{if}\ r_\mathrm{s} < 8\,\kpc,
    \end{cases}
\end{equation}
where $r_\mathrm{s}$ is the scale radius of the satellite. At fixed $r$, both $\Lambda$ and $\sigma$ depend only on the assumed masses and concentrations of the satellite and the host, respectively, with the concentration of the satellite having a greater impact on the magnitude of the force \citep{sawala_no_2025}. It enters the calculation through $r_\mathrm{s} = \rtwo / \ctwo$ in the Coulomb factor. A lower $\ctwo$ corresponds to a larger $r_\mathrm{s}$ and hence weaker dynamical friction. Dynamical friction is applied once the satellite is inside the host's $\rtwo$.

To account for the fact that the MW and M31 are similar in mass and the division between a host and a satellite is ambiguous, we distribute the dynamical friction proportionally between the two haloes. In this case, both the satellite and the host experience equal and opposite forces. In practice, we define corresponding accelerations as \citep{sawala_no_2025}
\begin{align}
    \dv{\textit{\textbf{v}}_\mathrm{s}}{t} &= \textit{\textbf{a}}_\mathrm{DF} \frac{M_\mathrm{h}}{M_\mathrm{s} + M_\mathrm{h}},\\
    \dv{\textit{\textbf{v}}_\mathrm{h}}{t} &= -\textit{\textbf{a}}_\mathrm{DF} \frac{M_\mathrm{s}}{M_\mathrm{s} + M_\mathrm{h}},
\end{align}
where $\textit{\textbf{v}}_\mathrm{i}$ and $M_\mathrm{i}$ are the velocity and mass of the satellite (s) and the host (h), and $\textit{\textbf{a}}_\mathrm{DF}$ is the acceleration due to dynamical friction computed using equation~\eqref{eq:dyn_fric}. Nevertheless, when calculating the magnitude of the force, a host and a satellite need to be assumed, for which the less massive halo will always act as the satellite.

\section{Comparison of future outcomes}\label{sec:results}
To enable comparison with previous works  \citep[e.g.][]{sawala_no_2025,zhou_influence_2026,wu_fate_2026}, we present the LG's future evolution within the next 10\,Gyr (even though our data extend to 15\,Gyr) and record MW--M31 merger times and distances within that time, unless otherwise specified. About 14\% of all 1017 analogues merge between 10 and 15\,Gyr in the cosmological simulation, about 12\% in the idealised simulations, and about 2\% in the SAM with two subhaloes.

\subsection{Effects of the number of subhaloes}
We follow the MW--M31 orbits of the final analogue sample using the SAM with up to six subhaloes included in the integration. All analogues contain at least two subhaloes. Table~\ref{tab:analogues} shows the final number of analogues $N_\mathrm{LG}$ with at least $N_\mathrm{sub}$ subhaloes for $2 \leq N_\mathrm{sub} \leq 6$. The number of analogues with exactly $N_\mathrm{sub}$ subhaloes rises from 29 for $N_\mathrm{sub} = 2$ to 164 for $N_\mathrm{sub} = 6$ and then decreases. $N_\mathrm{sub}$ includes all of the subhaloes in the analogue, and the number of satellites $N_\mathrm{sat}$ is the number of subhaloes after the two main haloes (i.e., the MW and M31 analogues), meaning that $N_\mathrm{sat}\equiv N_\mathrm{sub}-2$.
\begin{table}
	\centering
	\caption{Number of LG analogues with a subhalo number either at least or exactly $N_\mathrm{sub}$ subhaloes, up to six subhaloes, or equivalently, four satellites.}
	\label{tab:analogues}
	\begin{tabular}{cccc}
		\hline
		$N_\mathrm{sub}$ & $N_\mathrm{sat}$ & $N_\mathrm{LG}$ ($\geq N_\mathrm{sub}$) & $N_\mathrm{LG}$ ($=N_\mathrm{sub}$)\\
		\hline
		2 & 0 & 1017 & 29\\
        3 & 1 & 988 & 81\\
        4 & 2 & 907 & 143\\
        5 & 3 & 764 & 160\\
        6 & 4 & 604 & 164\\
		\hline
	\end{tabular}
\end{table}

\begin{figure*}
    \centering
    \includegraphics[width=\linewidth]{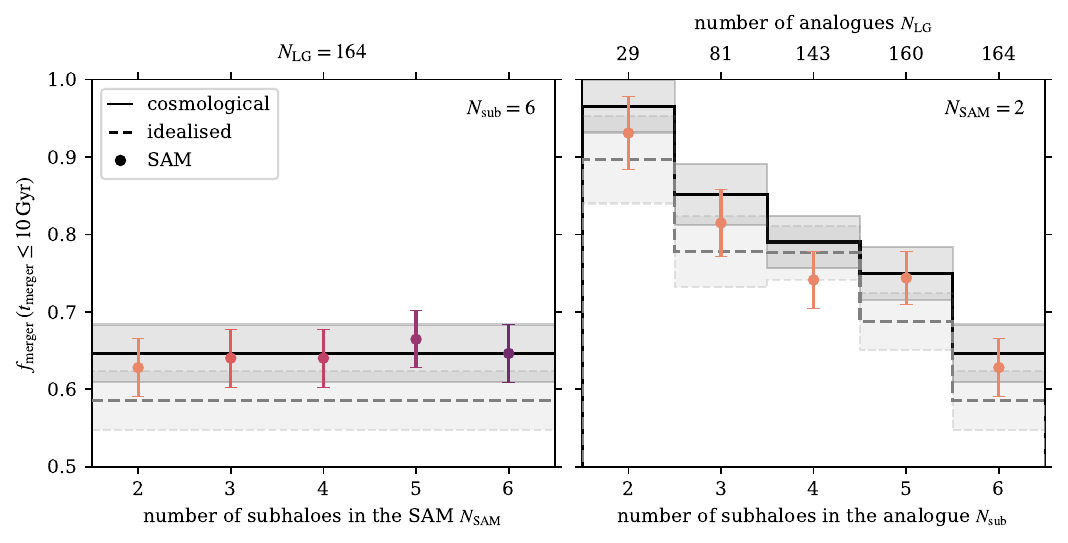}
    \caption{Fraction of LG analogues that merge within 10\,Gyr as a function of the number of subhaloes included in the SAM (on the left) and the number of subhaloes present in the analogue (on the right). The black line shows the prediction from the cosmological simulation, the grey dashed line shows the prediction from the idealised simulations, and the coloured points show the prediction from the SAMs. The error bands and bars show the binomial error for a finite sample. The left panel shows the same 164 analogues with exactly six subhaloes, and the right panel shows always the SAM with two-body integration. We note that the $N_\mathrm{SAM}=2$ values on the left panel and the $N_\mathrm{sub}=6$ values on the right panel correspond to the same data with $N_\mathrm{LG}=164$.}
    \label{fig:subhalo_effect}
\end{figure*}

When comparing the evolution of the analogues in the simulations and using the SAM, we must distinguish the number of subhaloes present in the analogue from the number of subhaloes included in the integration. To disentangle these from each other, we calculate how the fraction of analogues that merge within 10\,Gyr changes for
\begin{enumerate}
    \item the same analogues with exactly six subhaloes, when the number of subhaloes included in the SAM increases from two to six,
    \item different analogues with exactly two to six subhaloes, when the number of subhaloes included in the SAM is always two.
\end{enumerate}
The effect of increasing the number of subhaloes considered in the SAM or present in the analogue is shown in Fig.~\ref{fig:subhalo_effect}. The left panel shows how including more subhaloes in the SAM (i) can lead to a closer estimate to the cosmological prediction, as the number of subhaloes included in the integration more accurately represents the cosmological system. In the right panel, we see that as the number of subhaloes in the analogue grows (ii), the fraction of mergers decreases, from $\sim 95$\% for systems with no subhaloes in addition to the MW and M31, to $\sim 65\%$ for systems with exactly six subhaloes in the cosmological simulation. This trend is also reproduced both in the idealised simulations and in the SAMs. The fact that the trend is captured in the SAMs even when only the two most massive subhaloes are included in each case demonstrates that this trend is not a direct effect of the lower mass subhaloes, but instead, due to correlations of the MW--M31 system itself with the number of subhaloes.

\subsection{Examples of the future evolution of individual analogues}
\begin{figure*}
    \centering
    \includegraphics[width=\linewidth]{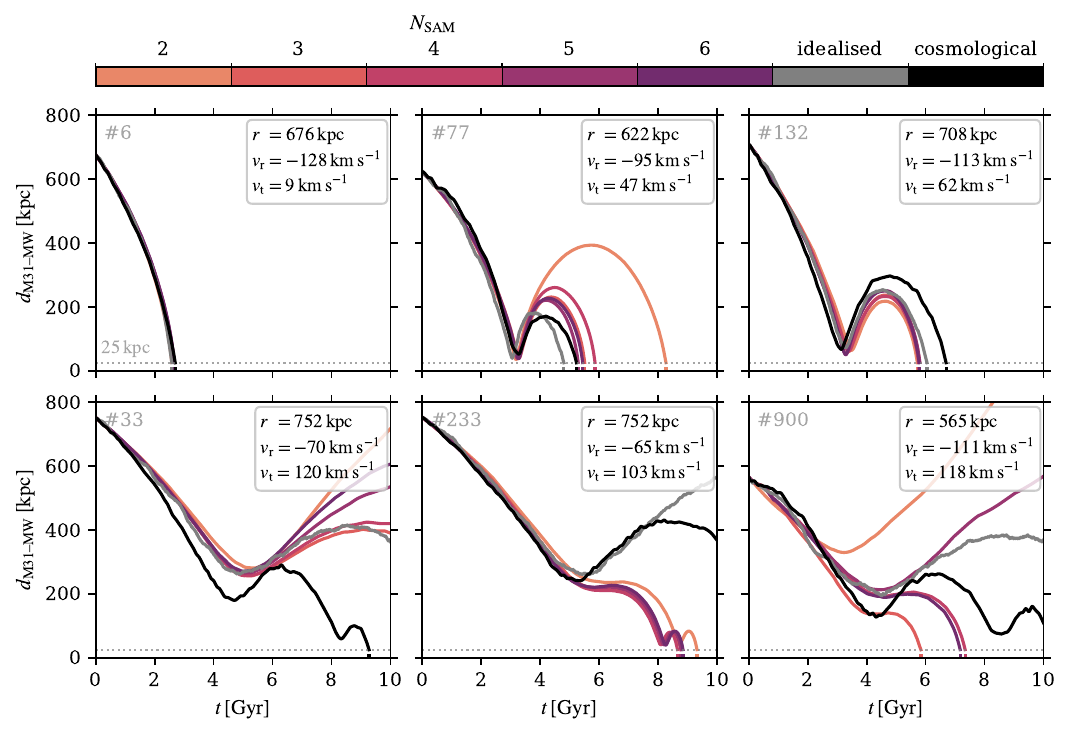}
    \caption{Time evolution of the MW--M31 distance $d_\mathrm{M31\mbox{--}MW}$ for six example analogues, same as in Fig.~\ref{fig:mass_evolution}. The cosmological simulation is shown in black, the idealised simulation is shown in grey, and the SAMs with 2--6 subhaloes are shown in colour. The upper left corner shows the analogue number, and the dotted grey line shows the merger threshold of 25\,kpc. The legend shows the initial separation, $r$, radial velocity, $v_\mathrm{r}$, and transverse velocity, $v_\mathrm{t}$ of the pair.}
    \label{fig:dist_evolution}
\end{figure*}

\begin{figure*}
    \centering
    \includegraphics[width=\linewidth]{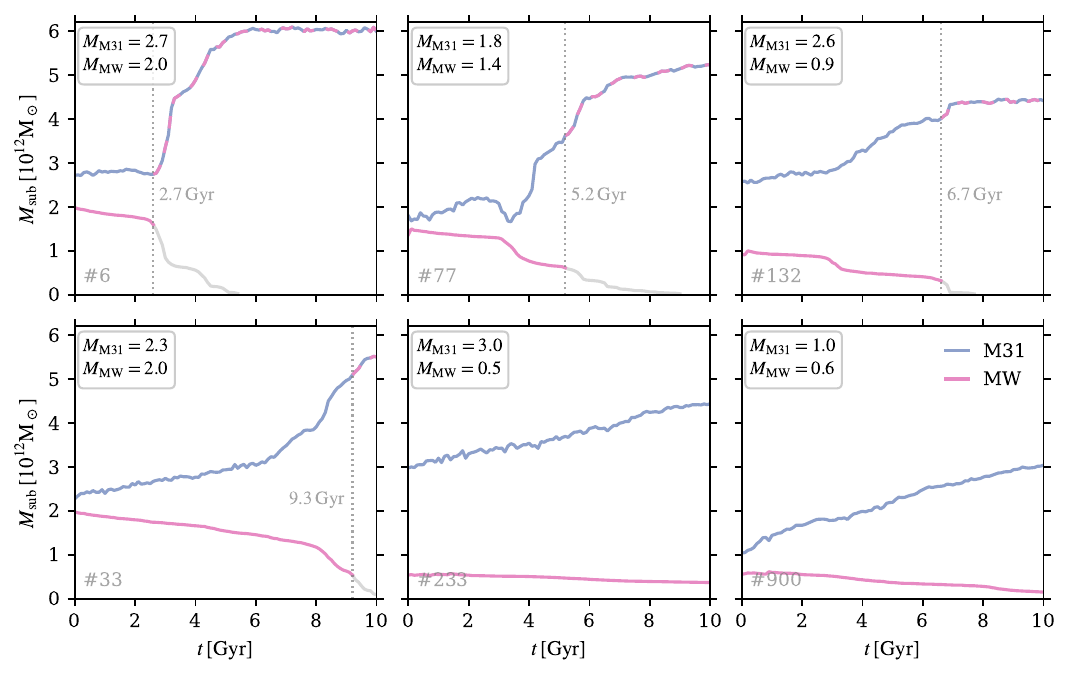}
    \caption{Time evolution of the MW and M31 subhalo masses $M_\mathrm{sub}$ for six example analogues, same as in Fig.~\ref{fig:dist_evolution}. The M31 is shown in blue and the MW in pink, with the grey line showing the subsequent MW mass evolution in the simulation after our set merger threshold. The lower left corner shows the analogue number. The legend shows the initial masses of the pair, and the dotted grey line marks the merger time corresponding to the set merger threshold of 25\,kpc.}
    \label{fig:mass_evolution}
\end{figure*}

We first compare the different predictions by looking at examples of the future evolution for individual LG analogues. Figs.~\ref{fig:dist_evolution} and \ref{fig:mass_evolution} show the evolution of the MW--M31 distance $d_\mathrm{M31\mbox{--}MW}$ and masses $M_\mathrm{sub}$ in the cosmological simulation for six example analogues. The distance evolution also includes the idealised simulations and the SAM result with up to six subhaloes included in the integration. The analogues shown are an illustrative sample of the different possible future scenarios, although more diverse evolutions also exist. All of the example analogues have at least six subhaloes. We note that the merger time shown in Fig.~\ref{fig:mass_evolution} corresponds to that set by the fixed threshold of 25\,kpc, while the complete merging of the subhaloes according to the simulation merger tree happens later. In these examples, the simulation resolves both subhaloes until they cross the adopted threshold.

In the three examples in the top row, both the idealised simulation and the semi-analytical integration capture the evolution of the cosmological simulation well, although in the case of analogue 77 only if $N_\mathrm{SAM} \ge 3$ subhaloes are included. Analogue 6 is an example of a head-on collision with a MW--M31 merger around 2.7\,Gyr, which can be explained by the present-day kinematics: a highly radial orbit with very small tangential velocity. Additionally, both subhaloes have relatively high initial masses, which increases the gravitational pull they experience towards each other. After the merger, the remnant continues to grow.

Analogue 77 shows a case where the two-body orbit overestimates the merger time, even though it shares the same first pericentre as the integration with three or more subhaloes. For both analogues 77 and 132, we expect that the higher transverse velocities relative to analogue 6 help delay the merger until the second pericentre. As the subhaloes come to interact with each other at a pericentre passage, some of their particles will become unbound. This can be seen as the decrease in the MW's mass as it loses its particles to the more massive subhalo. Some of the particles may momentarily not be bound to either subhalo, which explains the dip in M31's mass at the first pericentre passage for analogue 77.

The three examples in the bottom row are more diverse: For analogue 33, both the semi-analytical calculations and the idealised simulation predict a significantly larger first pericentre and subsequent evolution, and fail to predict the merger. The subhaloes have rather similar initial masses to analogue 6, but the higher initial separation combined with a very tangential orbit can lead to a completely opposite outcome.

For analogue 233, the idealised simulation largely follows the evolution, although it diverges near the first apocentre. By contrast, the semi-analytical calculations all incorrectly predict a merger. This analogue has the maximum initial mass difference allowed by our sample selection.

For analogue 900, the idealised simulation diverges after the first apocentre, while the results of the semi-analytical calculations strongly depend on the number of subhaloes, with some calculations incorrectly predicting a merger and some not predicting a close passage at all. This demonstrates the fact that the inclusion of additional subhaloes in the SAM does not necessarily make it converge towards the cosmological prediction, even though the population average gets closer to the cosmological value, as seen in Fig.~\ref{fig:subhalo_effect}. The simplified assumptions implicit in the SAM cannot capture the complexities of the underlying physical processes, such as external tidal fields and the mass transfer between the subhaloes, that the simulation is able to predict.

\subsection{Population-level behaviour of all analogues}
\begin{figure*}
    \centering
    \includegraphics[width=\linewidth]{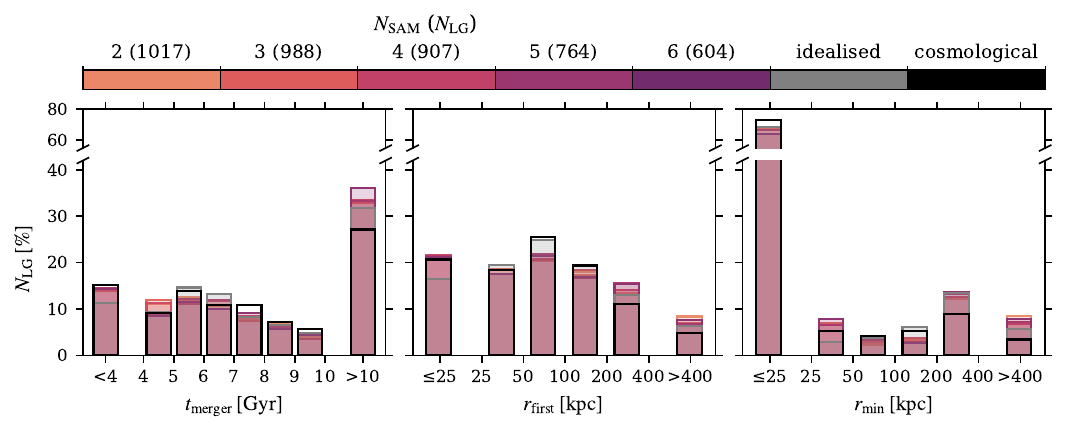}
    \caption{Distributions of MW--M31 merger times $t_\mathrm{merger}$ (on the left), first pericentre distances $r_\mathrm{first}$ (in the middle) and minimum separations $r_\mathrm{min}$ (on the right) of the LG analogues. The black outline shows the distributions in the cosmological simulation, the grey outline shows them in the idealised simulations, and the coloured bars show them in the SAMs with 2--6 subhaloes with the number in parentheses indicating the number of analogues in each case. Note the broken y-axis between 40--60\%.}
    \label{fig:histograms}
\end{figure*}

Fig.~\ref{fig:histograms} shows distributions of the merger times $t_\mathrm{merger}$, first pericentres $r_\mathrm{first}$, and minimum separations $r_\mathrm{min}\equiv \min(d_{\mathrm{M31}\mbox{--}\mathrm{MW}})$ in the final analogue sample. In the leftmost panel, we use bins of 1\,Gyr between 4 and 10\,Gyr in merger time, with separate bins for all earlier or later mergers. Both the idealised simulations and the SAMs overpredict non-mergers. In the cosmological simulation, about 27\% of the analogues do not merge, whereas in the idealised simulations and the SAMs this fraction increases to about 32\%. One factor contributing to this is the exclusion of matter beyond the LG member subhaloes: as there is no mass accretion from unesolved substructures, the idealised (and semi-analytical) galaxies are generally less massive than their cosmological counterparts, decreasing their chance of merger. Looking closer at the merging cases, we see that the SAMs slightly underpredict the number of late mergers and overpredict the number of early mergers for $N_\mathrm{SAM}=2\mbox{--}4$. In contrast to the SAMs, the idealised simulations overpredict the number of mergers at 5--6\,Gyr. The median merger time is 7.1\,Gyr in both simulations and 7.0--7.6\,Gyr in the SAMs, depending on the number of subhaloes included in the integration.

In the rightmost panel, all analogues that have merged within 10\,Gyr are found in the first bin of $r_\mathrm{min}\leq 25\,\kpc$, as determined by our merger threshold. In the middle panel, all analogues in the $r_\mathrm{first}\leq 25\,\kpc$ bin have merged on their first pericentre passage. For an analogue to have a definable pericentre within 10\,Gyr, the MW--M31 separation must reach at least one local minimum within that time. If the separation decreases monotonically until 10\,Gyr, the analogue is excluded from the first-pericentre analysis. In practice, this happens for under  1\% of the analogues considered in each method, so our conclusions remain unaffected.

Both the idealised simulations and the SAMs overpredict the fraction of non-merging orbits with minimum separations of 200--400\,kpc. At smaller separations, the idealised simulations underpredict the fraction of non-merging orbits with $25\,\kpc < r_\mathrm{min} < 50\,\kpc$ while the SAMs overpredict it. In the idealised simulations, where the centers are defined using the shrinking-sphere method, this can be attributed caused by strong tidal stripping and mixing in close pericenter passages. For the SAMs, the overprediction could be explained by the absence of mass transfer between the two main haloes.

\subsection{Correlations between individual predictions}
\begin{figure*}
    \centering
    \includegraphics[width=0.93\linewidth]{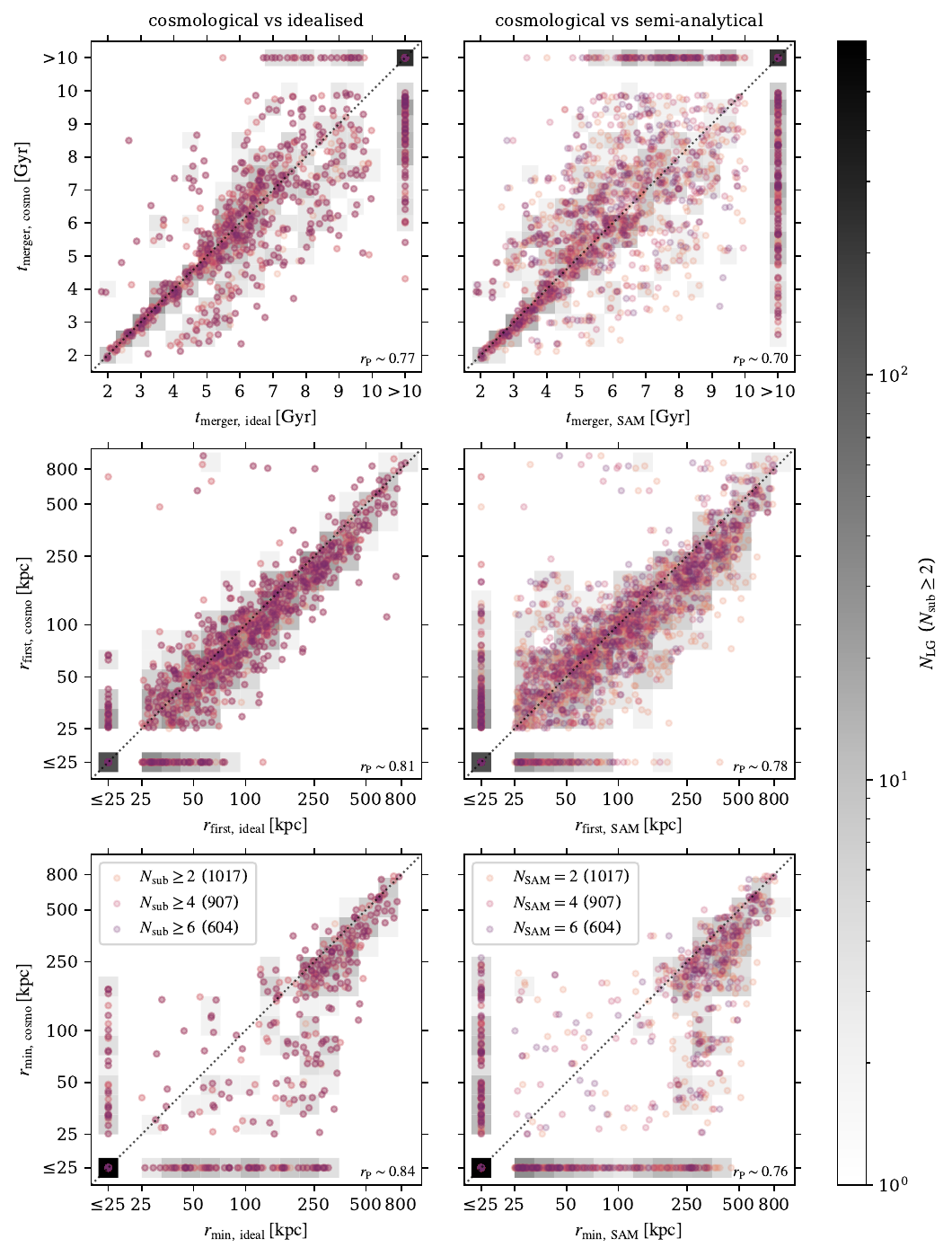}
    \caption{Merger times $t_\mathrm{merger}$, first pericentres $r_\mathrm{first}$, and minimum separations $r_\mathrm{min}$ for the cosmological simulation as a function of the idealised simulation prediction (on the left) and SAM prediction (on the right). We show the scatter for analogues with two or more, four or more, or six or more subhaloes and the corresponding SAMs, with the number in parenthesis indicating the number of analogues in each case. The black dotted lines show the 1:1 ratio, with the degree of linear dependence indicated by Pearson's correlation coefficient $r_\mathrm{P}$. The grey squares show a 2D histogram of the scatter for two or more subhaloes.}
    \label{fig:scatter_comparison}
\end{figure*}

While the distributions in Fig.~\ref{fig:histograms} compare the predictions of the different methods for the analogue population as a whole, they give no information about the differences in the prediction for individual analogues. For this purpose, Fig.~\ref{fig:scatter_comparison} shows the correlations in the merger times, first pericentres, and minimum distances between the cosmological simulation and the idealised simulations or the SAMs for individual analogues. The times and distances are binned similarly to the histograms, so that all mergers correspond to $t_\mathrm{merger}\leq10\,\Gyr$ and non-mergers to $r_\mathrm{min} > 25\,\kpc$. When estimating the degree of linear dependence between the two results using Pearson's correlation coefficient $r_\mathrm{P}$, these bins are not included. The $p$-values for all $r_\mathrm{P}$ are less than 0.001.

Comparing the two panels on each row with each other, we see that for the cosmological simulation, both times and distances are more strongly correlated with the idealised predictions than with the SAMs. This is not surprising, as the idealised simulations model dynamical friction and tidal effects within each analogue ab-initio, although they omit large-scale effects. In both cases, the minimum distances are more strongly correlated at $r_\mathrm{min} > 250\,\kpc$, and both simplified methods overpredict smaller minimum separations. For illustration, we also show a 2D histogram of the points for the full analogue sample with $N_\mathrm{sub}\geq2$ (and $N_\mathrm{SAM}=2$ for the SAM). We see that many of the points fall into the merging ($t_\mathrm{merger}>10\,\Gyr$) or non-merging ($r_\mathrm{min}\leq25\,\kpc$) bins for both methods.

\subsection{Merger fractions and their dependence on the initial state}
\begin{figure*}
    \centering
    \includegraphics[width=1\linewidth]{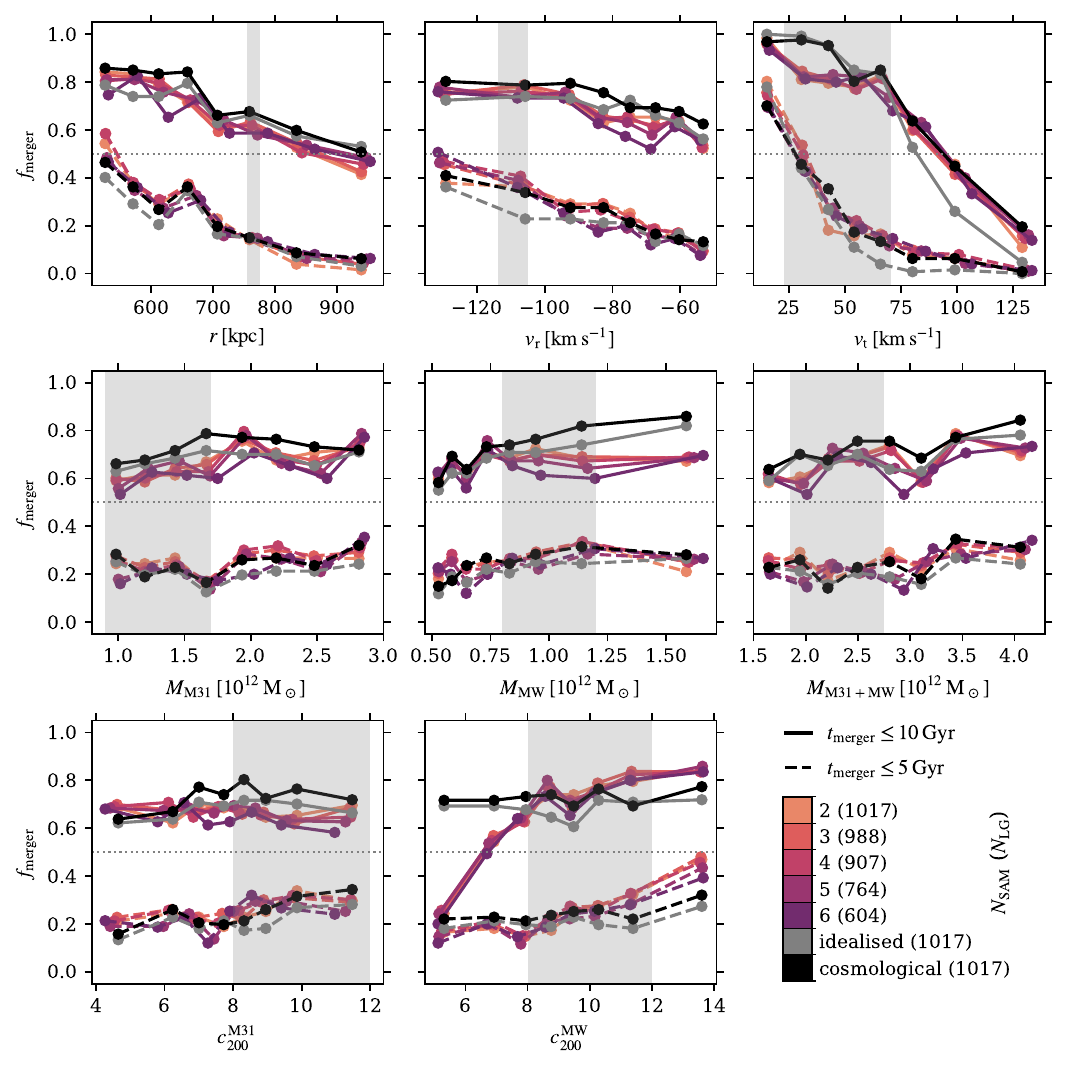}
    \caption{Merger fractions $f_\mathrm{merger}$ for the MW and M31 within 5 (dashed lines) and 10 (solid lines) \,$\Gyr$ as functions of different $z=0$ properties of the LG analogues. The top row shows the separation and the radial and transverse velocities of the MW--M31 pair, the middle row shows their individual and total masses, and the bottom row shows their individual concentrations. The black lines show the fractions from the cosmological simulation, the grey lines show them from the idealised simulations, and the coloured ones show them from the SAMs with 2--6 subhaloes. The numbers in parentheses are the number of analogues included in each case. The grey band shows the $1\sigma$ uncertainty region of the reference values from Table~\ref{tab:selection_criteria}.}
    \label{fig:fractions}
\end{figure*}

Fig.~\ref{fig:fractions} shows the fractions of analogues with a MW--M31 merger, $f_\mathrm{merger}$, within 5 and 10\,$\Gyr$ in the simulations and the SAMs, and how those depend on the different $z=0$ properties listed in Table~\ref{tab:selection_criteria}. The fractions are calculated in eight bins of equal analogue number in each bin, which for the total sample corresponds to 127 analogues in each bin. Any leftover analogues from an uneven division go to the last bin.

In agreement with the distributions in Fig.~\ref{fig:histograms}, we see that within 5\,Gyr, all three methods predict roughly the same number of mergers, with the SAMs slightly overpredicting and the idealised simulations underpredicting the fraction in most cases. Within 10\,Gyr, the SAM generally underpredicts the merger fraction. Since the SAM misses some important physical processes naturally present in a (cosmological) $N$-body simulation, adding more subhaloes does not always shift the SAM prediction closer to the simulation ones. For most properties, the predictions follow the same trends but this is not always the case.

When looking at the individual properties, we see that some of them have a clear effect on the merger fraction, while others do not. On the top row, we have the separation and the velocity components of the MW--M31 pair. Intuitively, a smaller initial separation $r$ corresponds to a higher chance of a merger, which is true for both cut-off times. The merger fraction only weakly depends on the initial radial velocity $v_\mathrm{r}$, although especially within 5\,Gyr, a more negative radial speed increases $f_\mathrm{merger}$, as it leads to a faster approach of the two subhaloes. The transverse velocity $v_\mathrm{t}$ has a great impact on the merger probability, with smaller initial tangential speed suggesting a near-definitive merger and higher one a near non-merger for all cases. This is expected, as a higher tangential speed leads the galaxies off a more radial orbit. There is a degeneracy between $v_\mathrm{t}$ and the merger threshold, as for mergers happening on first pericentres, $v_\mathrm{t}$ directly determines the impact parameter. However, over the range of velocities we consider, only about 20\% of analogues merge on their first pericentre, and most mergers happen as the pericentre decays on multiple passages and falls below the merger threshold. In contrast to most of the other $z=0$ properties, the overall trend of the merger fraction is very different between the two cut-off times, with $50\,\kmps \lesssim v_\mathrm{t} \lesssim 100\,\kmps$ indicating a significantly lower merger probability within 5\,Gyr than within 10\,Gyr.

The middle row shows the individual and combined masses of M31 and the MW. In general, higher masses correspond to more analogues merging, as the subhaloes experience a greater gravitational pull towards each other and enhanced dynamical friction. In both the cosmological and idealised simulations, the mass of the MW has a greater effect on the merger fraction than in the SAMs, for which the predicted $f_\mathrm{merger}$ within 10\,Gyr are about 15--20 percentage points lower at high MW masses. The deviation can be explained by the dynamical friction in the SAM scaling with the ``satellite'' mass, namely the MW in this case, leading to a larger error as the mass increases.

The bottom row shows the dependence of $f_\mathrm{merger}$ on the concentrations of M31 and the MW. As M31 enters the dynamical friction calculation as the ``host'', its concentration does not significantly affect the merger probabilities. However, the concentration of the MW, which is considered the ``satellite'' in equation~\ref{eq:dyn_fric}, strongly affects the merger probability in the semi-analytical calculations. For MW concentrations near $10$, which includes most of our sample, the model predicts the merger fraction in the simulations reasonably well. However, at lower concentrations, the fraction of mergers is strongly underpredicted relative to the cosmological and idealised simulations, while at higher ones, it is systematically overpredicted.

Each panel shows the conditional merger fraction for one $z=0$ property. Hence, some fluctuations seen in the lines may reflect dependencies on the other properties (e.g., the total mass $M_\mathrm{M31+MW}$ is related to the individual masses $M_\mathrm{M31}$ and $M_\mathrm{MW}$), and should not be attributed solely to the plotted properties. We explore some of these degeneracies in Sec.~\ref{sec:KDEs}.

\subsection{Kernel density estimation of conditional merger fractions}\label{sec:KDEs}
To study further how the merger fraction in our sample depends on the initial state of the system and on the evolution model, we calculate kernel density estimates (KDE) of the fraction of merging LG analogues, conditional on two $z=0$ properties at a time. We use a Gaussian kernel with the smoothing parameter of $h_\mathrm{s} = 0.48$. Appendix~\ref{appendix:KDE} describes the KDE calculation and $h_\mathrm{s}$ determination in more detail.

\begin{figure*}
    \centering
    \includegraphics[width=\linewidth]{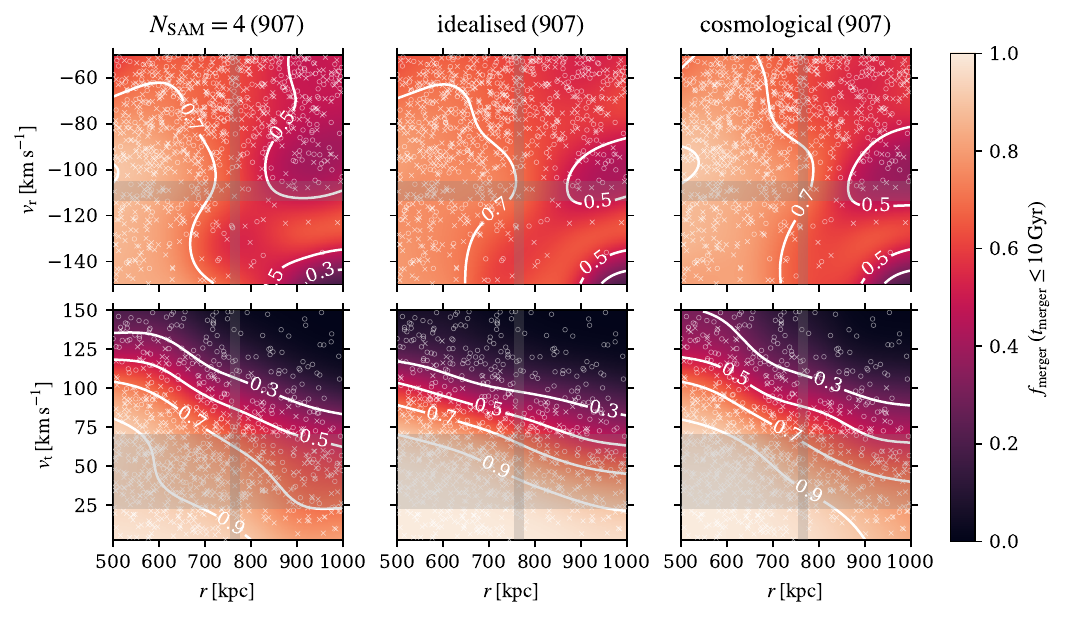}
    \caption{KDEs of the conditional merger fractions among the LG analogues within 10\,Gyr for pairs of kinematic properties at $z=0$, with lighter colours correspond to a higher merger fraction. The top row shows the $v_\mathrm{r}\mbox{--}r$ and the bottom row the $v_\mathrm{t}\mbox{--}r$ dependence. The leftmost column shows the SAM prediction with four subhaloes, the middle column shows the result from the idealised simulations, and the rightmost column shows the cosmological prediction. All panels show the same 907 analogues with four or more subhaloes. The white contours mark the 0.3, 0.5, 0.7, and 0.9 fractions. The white crosses show individual merging and circles non-merging analogues. The grey bands show the $1\sigma$ uncertainty region of the reference values from Table~\ref{tab:selection_criteria}.}
    \label{fig:heatmap_kinematics}
\end{figure*}

In Fig.~\ref{fig:heatmap_kinematics}, we show KDEs of the merger fraction conditional on pairs of the initial kinematic properties of LG analogues. We compare the estimate from the simulations and $N_\mathrm{SAM}=4$ for the same 907 LG analogues with four or more subhaloes. The top row shows the estimate conditional on the initial radial velocity and separation. There is a strong $r$ dependence but only a weak $v_\mathrm{r}$ dependence, with low approach velocities ($v_\mathrm{r}$ closer to zero) resulting in a slightly lower merger fraction. In general, the idealised simulations better capture the trends in the cosmological simulation, such as the lower merger probability at high $r$ and $v_\mathrm{r}\sim -100\,\kmps$, although at small $r$ and more negative $v_\mathrm{r}$, it agrees better with the SAM prediction. On the bottom row, we see a strong $v_\mathrm{t}$ and $r$ dependence of the merger fraction, which is evident also in Fig.~\ref{fig:fractions}. The combination of low $v_\mathrm{t}$ and low $r$ leads to a higher merger probability and vice versa. The overall trend of the $v_\mathrm{t}\mbox{--}r$ dependence is captured well with both the idealised simulations and the SAM. We note that the parameter space in the KDEs is not equally sampled, and in areas of low number density, the estimate can be dominated by confounding factors of a few individual systems.

\begin{figure*}
    \centering
    \includegraphics[width=\linewidth]{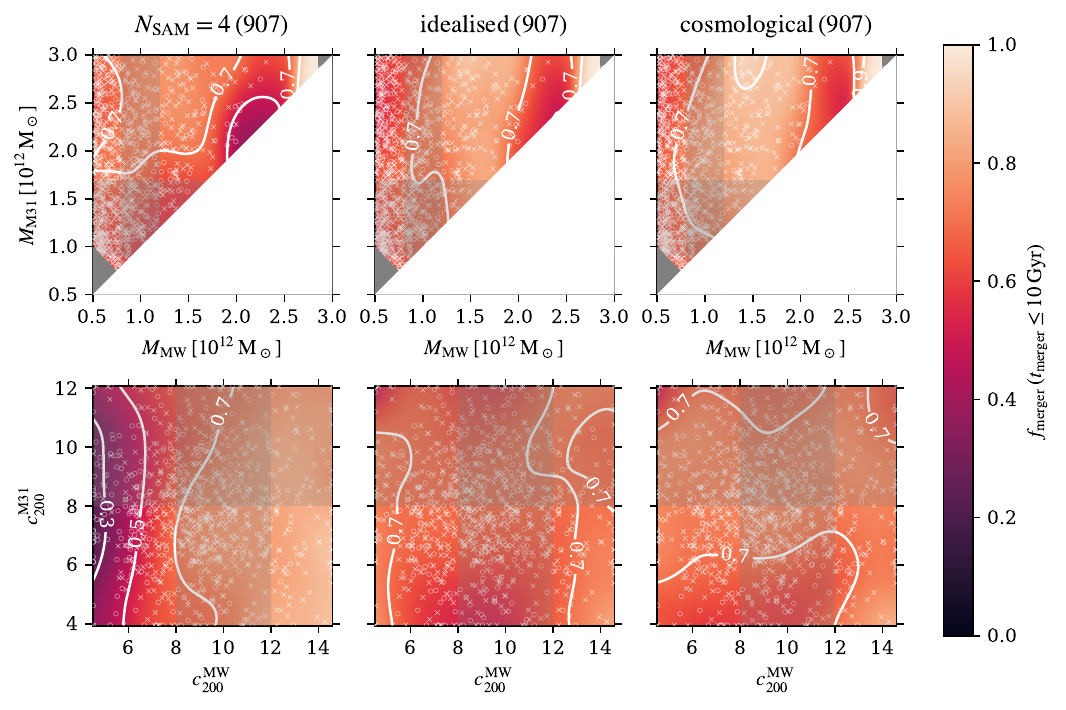}
    \caption{Same as Fig.~\ref{fig:heatmap_kinematics} but for the MW and M31 masses and concentrations. The top row shows the $M_\mathrm{M31}\mbox{--}M_\mathrm{MW}$ dependence, where the unphysical area of $M_\mathrm{MW} > M_\mathrm{M31}$ is coloured white. The grey triangles show areas which we do not sample, namely the lower left corner where $M_\mathrm{M31+MW} < 1.5\times10^{12}\,\Msun$. The bottom row shows the $\ctwo^\mathrm{M31}\mbox{--}\ctwo^\mathrm{MW}$ dependence for the $2\sigma$ range of the sampled $\ctwo$ values, which is the region that contains most of the samples.}
    \label{fig:heatmap_masses}
\end{figure*}

Figure~\ref{fig:heatmap_masses} shows similar KDEs of the conditional merger fraction as a function of the masses, $M_\mathrm{M31}$ and $M_\mathrm{MW}$, and concentrations, $\ctwo^\mathrm{M31}$ and $\ctwo^\mathrm{MW}$, of the two main haloes. Due to the unevenly sampled parameter space, we restrict each concentration axis to the $2.5^\mathrm{th}\mbox{--}97.5^\mathrm{th}$ percentile range of the corresponding $\ctwo$ distribution. We remind the reader that, by definition, $M_\mathrm{M31} \geq M_\mathrm{MW}$, and $M_\mathrm{M31+MW} \ge 1.5 \times 10^{12}\,\Msun$, which accounts for the masked spaces in the top panels. We find that the merger fraction increases slightly with both masses, consistently between the three methods, as shown in Figure~\ref{fig:fractions}. By contrast, the dependence on concentration differs significantly between the simulations and the SAM. In particular, the concentration of the lower-mass halo, $\ctwo^\mathrm{MW}$, strongly affects the merger fraction in the SAM. At typical main-halo concentrations of $c\sim10$, the merger probabilities are comparable, but at low concentrations, the SAM significantly underpredicts the merger fraction, while overpredicting it at higher ones. The concentration of the higher-mass halo, $\ctwo^\mathrm{M31}$, has no significant impact on the merger fraction in any of the three methods.

\subsection{Bias in simplified merger predictions}
Finally, we examine the differences between predicted merger times and their dependence on $z=0$ properties of the individual analogues. Comparing the results of the cosmological simulation with those of either the idealised simulations or the SAM, we define the time differences
\begin{equation}
\begin{aligned}
\Delta t_{\mathrm{merger},\,\mathrm{ideal}}
    &\equiv t_{\mathrm{merger},\,\mathrm{cosmo}}
          - t_{\mathrm{merger},\,\mathrm{ideal}}, \\
\Delta t_{\mathrm{merger},\,\mathrm{SAM}}
    &\equiv t_{\mathrm{merger},\,\mathrm{cosmo}}
          - t_{\mathrm{merger},\,\mathrm{SAM}}.
\end{aligned}
\end{equation}
for analogues with four or more subhaloes (using $N_\mathrm{SAM} = 4$), and merger times $t_{\mathrm{merger},\,\mathrm{ideal/SAM}} < 10\,\Gyr$. A positive difference means that the simplified model predicts an earlier merger, and vice versa. To reduce bias towards negative differences when $t_\mathrm{merger,\,ideal/SAM}\sim10\,\Gyr$, we include merger times in the cosmological simulation for up to 15\,Gyr. We limit the sample of 907 analogues with $N_\mathrm{sub}\geq4$ to those that have a merger in both cases, i.e.,  $t_\mathrm{merger,\,cosmo} < 15\,\Gyr$ and $t_\mathrm{merger,\,ideal/SAM} < 10\,\Gyr$, resulting in 601 LG analogues for the comparison between the cosmological and idealised simulations and 594 analogues for the comparison between the cosmological simulation and the SAM.

\begin{figure*}
    \centering
    \includegraphics[width=\linewidth]{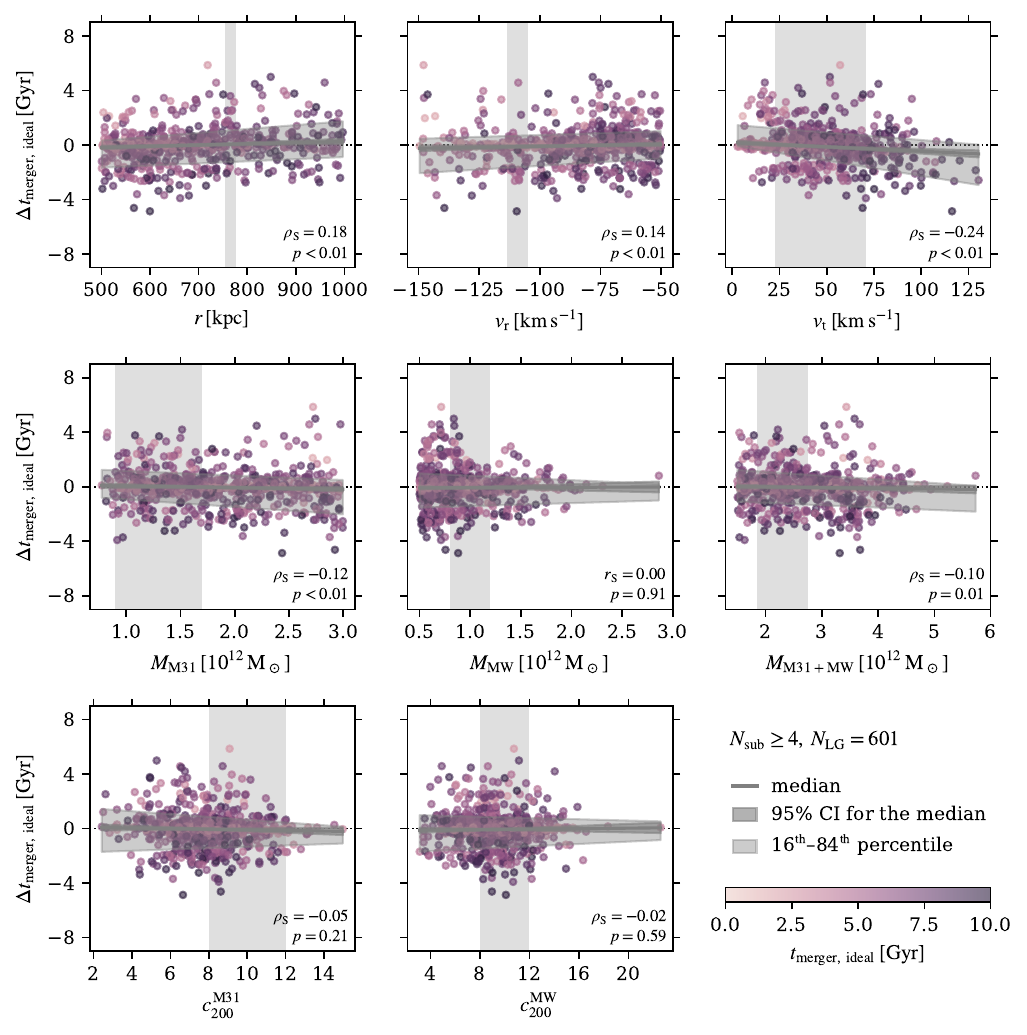}
    \caption{Merger time difference between the cosmological and idealised simulations, $\Delta t_\mathrm{merger,\,ideal} \equiv t_\mathrm{merger,\,cosmo} - t_\mathrm{merger,\,ideal}$, as functions of different $z=0$ properties for LG analogues with four or more subhaloes. The scatter is coloured by the merger time in the idealised simulations, with darker colours corresponding to higher times. The grey solid line shows the median fit to the data, with the dark grey band showing the 95\% confidence interval (CI) of the fit. The light grey horizontal band shows the $16^\mathrm{th}\mbox{--}84^\mathrm{th}$ percentile range of the data. On the lower right corner, we show Spearman's correlation coefficient $\rho_\mathrm{S}$ and the corresponding $p$-value. They grey vertical bars show the $1\sigma$ uncertainty region of the reference values from Table~\ref{tab:selection_criteria}.}
    \label{fig:delta_t_ideal}
\end{figure*}

\begin{figure*}
    \centering
    \includegraphics[width=\linewidth]{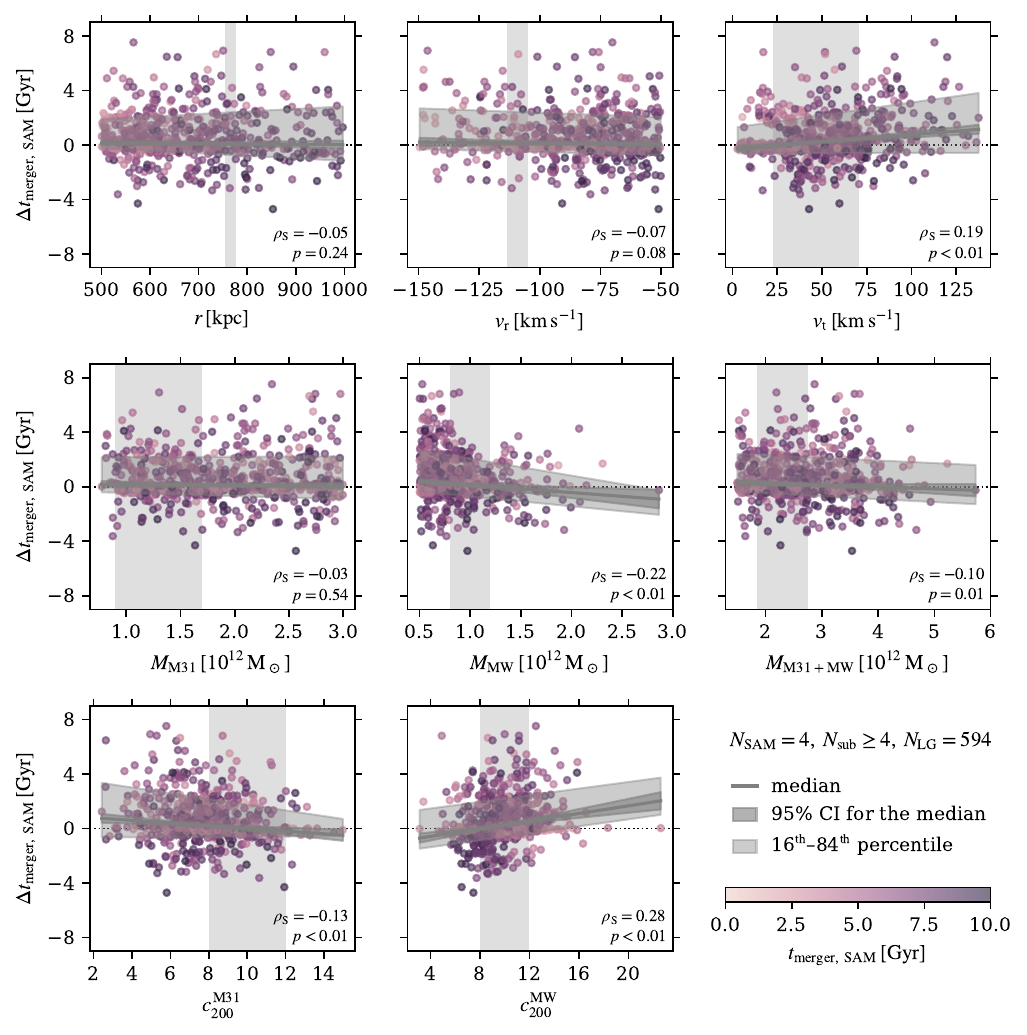}
    \caption{Same as Fig.~\ref{fig:delta_t_ideal} but for the cosmological simulation and the SAM (with $N_\mathrm{SAM}=4$), $\Delta t_\mathrm{merger,\,SAM} \equiv t_\mathrm{merger,\,cosmo} - t_\mathrm{merger,\,SAM}$.}
    \label{fig:delta_t_SAM}
\end{figure*}

Figs.~\ref{fig:delta_t_ideal} and \ref{fig:delta_t_SAM} show the merger time differences for the idealised simulations and the SAM, respectively, as functions of the same $z=0$ properties as shown in Fig.~\ref{fig:fractions}. We colour the analogues by their merger times in the idealised simulations (or the SAMs) to indicate the corresponding merger time in the cosmological simulation. On each panel, we show the degree of correlation between the time difference and the specific $z=0$ property using Spearman's correlation coefficient $\rho_\mathrm{S}$. The merger time prediction of the idealised simulations is largely unbiased and independent of the individual $z=0$ properties, with a slight underprediction ($\Delta t_\mathrm{merger,\,ideal}>0$) at higher separations and a slight overprediction ($\Delta t_\mathrm{merger,\,ideal}<0$) at more negative radial velocity and higher transverse velocity. The SAM shows the opposite trend and slightly underpredicts the merger time for analogues with higher transverse velocities. Compared to the cosmological simulation, the analogues tend to merge later in the idealised simulations and earlier in the SAM, with the median difference in merger times in the respective matched samples being $-0.07\,\Gyr$ for the former and $0.11\,\Gyr$ for the latter.

However, for individual analogues, $\Delta t_{\mathrm{merger},\,\mathrm{ideal}}$ shows significant scatter that also depends on the $z=0$ parameters. The scatter increases with decreasing MW mass, increasing transverse velocity, and to a lesser extent, with decreasing halo concentrations. In this matched sample, the median absolute difference in merger time is $0.54\,\Gyr$, with a $10^\mathrm{th}\mbox{--}90^\mathrm{th}$ percentile interval of $[0.07, 2.43]\,\Gyr$.

The merger time prediction of the SAM shows even greater scatter, and for some parameter choices, also significant bias. In particular, $\Delta t_{\mathrm{merger},\,\mathrm{SAM}}$ decreases slightly with M31 concentration ($\rho_\mathrm{S} = -0.13)$ and increases strongly with MW concentration ($\rho_\mathrm{S} = 0.28)$. At high MW concentrations, the SAM tends to predict too early mergers. Unlike in the idealised simulations, in the SAM the merger time difference also has a clear dependence on the mass of the lower-mass halo, while the dependence of $\Delta t_{\mathrm{merger},\,\mathrm{SAM}}$ on $v_\mathrm{t}$ is the opposite of that seen for $\Delta t_{\mathrm{merger},\,\mathrm{ideal}}$. Across this matched sample, the median absolute difference in merger time is $0.78\,\Gyr$, with a $10^\mathrm{th}\mbox{--}90^\mathrm{th}$ percentile interval of $[0.09, 3.05]\,\Gyr$.

It is worth noting that, by definition, $\Delta t_{\mathrm{merger},\,\mathrm{ideal}}$ and $\Delta t_{\mathrm{merger},\,\mathrm{SAM}}$ each only consider analogues that have merged in both methods, i.e., they exclude analogues where the two methods make different predictions on whether a merger occurs at all. The fraction of analogues for which the simplified methods make a different prediction about a merger within 10\,Gyr than the cosmological simulation is higher in the SAM than in the idealised simulations. Rather than a direct prediction of the uncertainty of either method, the quoted results should thus be interpreted as a lower bound for the full uncertainty.

\section{Discussion \& Conclusions}\label{sec:discussion}
Previously, the MW--M31 merger prediction has been mainly studied using semi-analytical orbital models that sample the observational uncertainties of the LG's present-day state. However, in some regions of parameter space, these methods can introduce a systematic bias into the merger prediction that follows from the adopted simplified assumptions. Our results highlight the sensitivity of the SAMs to the assumed halo concentrations, which is found to be more pronounced for the MW subhalo than for the M31 subhalo. The difference in the significance of the effect can be understood by the role each halo plays in the dynamical friction treatment. As noted in \cite{sawala_no_2025}, despite the force symmetrisation, both haloes are assigned distinct ``host'' and ``satellite'' roles, and the dynamical friction strength is explicitly adjusted based on only the satellite's scale radius. As was also demonstrated using simple $N$-body simulations in \cite{sawala_no_2025}, this calibration, initially performed by \cite{jethwa_magellanic_2016} for MW--LMC interactions, appears valid at typical concentrations, but can over- or underestimate the dynamical friction strength for haloes with higher or lower concentrations.

In previous studies of the MW--M31 merger \citep[e.g.,][]{sawala_no_2025,wu_fate_2026,zhou_influence_2026}, halo masses and concentrations are held fixed during each integration. Specifically, \citet{sawala_no_2025} used $\ctwo=10\pm2$ for both galaxies, while \citet{wu_fate_2026} chooses a higher value of $\ctwo^\mathrm{M31}=15\pm2.5$ for M31. When the observable uncertainties are sampled in the previous semi-analytical studies, the lower-mass ``satellite" halo can have the high concentration drawn for M31. We have shown that at these concentrations, the SAM is prone to significant overprediction of the merger fraction. This highlights the need for $N$-body, if not cosmological simulations for a realistic prediction of the future orbits. 

We have investigated the evolution of approximately 1\,000 LG-like systems in a cosmological $N$-body simulation from the present day to 10\,Gyr into the future. We have compared the evolutions in the cosmological simulation with those in idealised $N$-body simulations, and in a commonly used semi-analytical orbital model. We find that the simplified models approximately reproduce the overall merger fraction and merger time, although compared to the cosmological simulation, the SAM underestimates the dependence on the mass and significantly overestimates the dependence on the concentration of the lower-mass halo, matching the cosmological results only over a relatively narrow range in $\ctwo$ values. 

Regardless of the chosen method, however, our results show a clear dependence of the MW--M31 merger probability on their relative transverse velocity. For transverse velocities $v_\mathrm{t}\sim 30\,\kmps$, all methods predict a high merger fraction within 10\,Gyr in our sample. At higher transverse velocities, the merger probability depends strongly on $v_\mathrm{t}$ but also more on the other unknown variables, including the masses and the properties of additional LG members.

With the central role of $v_\mathrm{t}$, accurate proper motions for M31 remain the most important determinant of the merger probability. However, given the substantial uncertainties introduced by modelling choices means that predicting the future evolution of the Milky Way and of the Local Group beyond the mere existence of a merger will also require us to move beyond the simplest simulation methods.

\section*{Acknowledgements}
We thank Atte Keitaanranta for insight into the simulation set-up and Kyle Oman for helpful discussions about calculating halo concentrations. 
J.H.~acknowledges the support of the Magnus Ehrnrooth Foundation. J.H., T.S.,~and G.R.~acknowledge support by Research Council of Finland grants 354905 and 339127. 
P.H.J.~acknowledges the support of the Research Council of Finland grant 339127 and the Finnish Society of Sciences and Letters. 
A.R.~acknowledges the support of the Deutsche Forschungsgemeinschaft (DFG, German Research Foundation) under Germany’s Excellence Strategy - EXC-2094 - 390783311 of the DFG Cluster of Excellence `ORIGINS’. 
This work used facilities hosted by the CSC—IT Centre for Science, Finland.

We list here author contributions based on the Contributor Role Taxonomy (CRediT) system:
\textbf{JH}: conceptualization, data curation, formal analysis, investigation, methodology, validation, visualization, writing – original draft. 
\textbf{TS}: conceptualization, methodology (idealised simulations), supervision, writing – original draft. 
\textbf{GR}: conceptualization, methodology (initial conditions), writing – review and editing. 
\textbf{MK}: methodology (idealised simulations), writing – review and editing. 
\textbf{PHJ}: writing – review and editing. 
\textbf{AR}: writing – review and editing.

\textit{Software}: 
\gadget{} \citep{springel_simulating_2021}, 
\textsc{GravHopper} \citep{gravhopper}, 
\textsc{galpy} \citep{bovy_galpy_2015}, 
{NumPy} \citep{harris_array_2020}, 
{SciPy} \citep{virtanen_scipy_2020}, 
{Matplotlib} \citep{hunter_computing_2007}, 
{Seaborn} \citep{waskom_seaborn_2021}, 
{Statsmodels} \citep{perktold_statsmodelsstatsmodels_2024}.

\section*{Data Availability}
The analysis scripts used to generate the figures in this paper and the necessary data to run them will be made available at \href{https://github.com/jennihakkinen/local-group-future}{github.com/jennihakkinen/local-group-future}. The raw simulation data are not publicly available due to their large size, but access to the $z=0$ snapshot and subsequent group catalogues can be facilitated upon reasonable request.



\bibliographystyle{mnras}
\bibliography{ref} 




\appendix

\section{Numerical Convergence}\label{appendix:resolution}
To demonstrate that the particular numerical choices of our idealised $N$-body simulations (and by implication, the cosmological simulation, which uses the same mass resolution and softening with smaller time steps) do not substantially affect our results, we have performed the following variations with respect to our default model. Figure~\label{fig:dist_evolution_convergence} shows the evolution of the same six systems shown in Fig.~\ref{fig:dist_evolution}~and~\ref{fig:mass_evolution}. In black, we show the evolution of the MW--M31 distance $d_\mathrm{M31\mbox{--}MW}$ in our fiducial setup, using the same mass resolution as in the cosmological simulation with a particle mass of $m_\mathrm{dm}=8.4\times10^{8}\,\Msun$, gravitational softening using a spline kernel with a softening length of $\epsilon_\mathrm{ideal}=5.6$\,kpc, and $\Delta t=2\,$Myr time steps. Orange lines show the same systems, but integrated using the default Plummer softening in \textsc{GravHopper} with the same softening length. Pink lines show the evolution with a $5\times$ higher particle mass resolution of $m_\mathrm{dm}=1.7\times10^{8}\,\Msun$. Purple lines show the evolution with a $5\times$ smaller time steps, $\Delta t=0.4\,$Myr. All results are very similar across the different numerical choices, with the analogues showing the same qualitative behaviour in each case.
\begin{figure*}
    \centering
    \includegraphics[width=\linewidth]{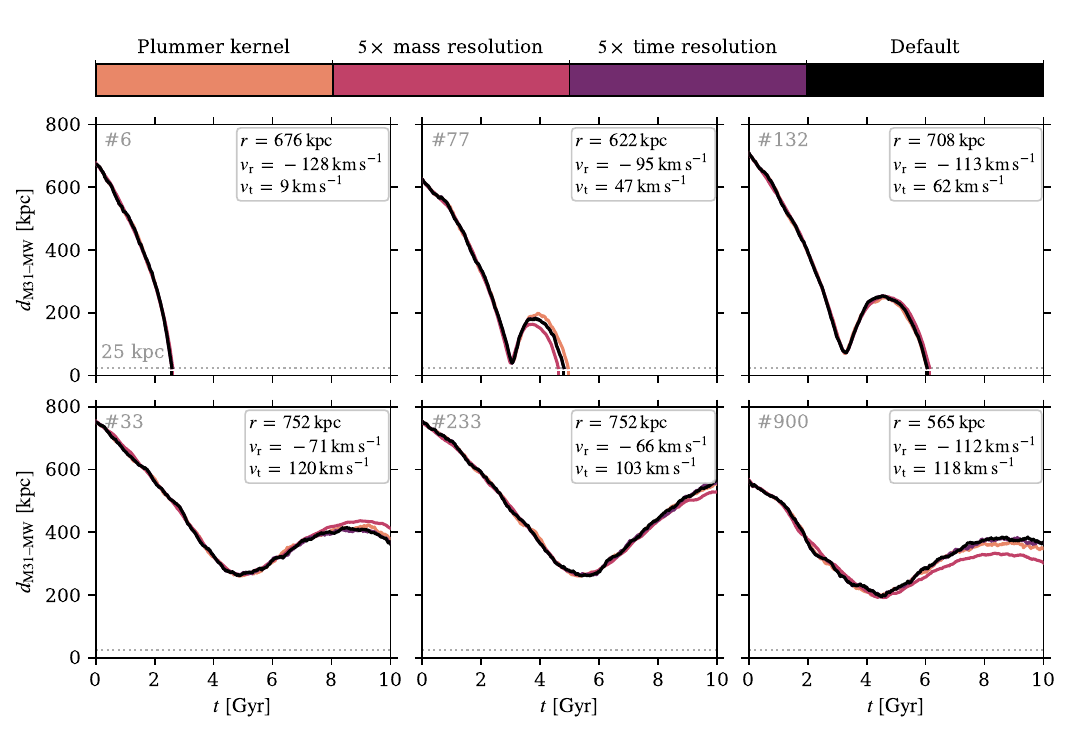}
    \caption{Comparison of the evolution MW--M31 distance $d_\mathrm{M31\mbox{--}MW}$ in the $N$-body integration with different numerical parameters, for the same six analogues shown in Figs.~\ref{fig:dist_evolution}~and~\ref{fig:mass_evolution}. Black lines show the results with the default parameters. Orange lines use a Plummer softening kernel, red lines use $5\times$ higher mass resolution, and purple lines use $5\times$ higher time resolution.}
    \label{fig:dist_evolution_convergence}
\end{figure*}

\section{Kernel density estimation}\label{appendix:KDE}
To visualise the dependence of the merger fraction of our LG analogues on pairs of $z=0$ properties, we create a two-dimensional grid of $200\times200$ points for each pair and calculate the smoothed conditional merger fraction for the analogue sample using Gaussian KDE. The probability of a merger at point $\vb{x}$ determined by $i=1,\dots, N$ data points $\vb{x}_i$ on the grid is given by the density of mergers at that point divided by the total density of events at that point,
\begin{equation}
    P(t_\mathrm{merger}\leq10\,\Gyr | \vb{x}) = \frac{\sum_{i=1}^N m_i K_H(\vb{x} - \vb{x}_i)}{\sum_{i=1}^N K_H(\vb{x} - \vb{x}_i)},
\end{equation}
where $m_i$ is a binary indicator of a merger, defined as being 1 for mergers and 0 for non-mergers. We use a Gaussian kernel with the smoothing (or bandwith) matrix $H$,
\begin{equation}
    K_H = \frac{1}{2\pi |H|^{1/2}} \exp\left(-\frac{1}{2}d_\mathrm{M}^2\right),
\end{equation}
where the squared Mahalanobis distance,
\begin{equation}
    d_\mathrm{M}^2 = (\vb{x} - \vb{x}_i)^\mathrm{T} H^{-1} (\vb{x} - \vb{x}_i),
\end{equation}
takes into account the covariances between the $x$ and $y$ properties on the grid. The scaled covariance (or smoothing) matrix is given by
\begin{equation}
    H = \frac{h_\mathrm{s}^2}{N - 1} \sum_i^N (\vb{x}_i - \bar{\vb{x}}) (\vb{x}_i - \bar{\vb{x}})^\mathrm{T},
\end{equation}
where $h_\mathrm{s}$ is the smoothing parameter that scales the smoothing length of the density field., and $\bar{\vb{x}}$ is the mean of the data points. We use a global smoothing parameter of $h_\mathrm{s} = 0.48$ for all the KDEs in Figs.~\ref{fig:heatmap_kinematics} and \ref{fig:heatmap_masses}, which is determined by the leave-one-out method: we predict the probability density of a point on the grid using the densities of all the other points on the grid and then measure the difference of that prediction to the actual measured density at that point. In the SciPy implementation of Gaussian KDE, $h_\mathrm{S}$ is by default defined by Scott's rule,
\begin{equation}
    h_\mathrm{Scott} = N^{-(D + 4)^{-1}},
\end{equation}
where $D$ is the number of dimensions. In our case, $N=907$ and $D=2$. To find the optimal smoothing scale, we repeat the leave-one-out method for $h_\mathrm{s} = C h_\mathrm{Scott}$, where $C$ is a constant factor varied between 0.5 and 2.0. We find the optimal density prediction when $C=1.5$, resulting in $h_\mathrm{s}=0.48.$


\bsp	
\label{lastpage}
\end{document}